\documentclass[12pt]{article}

\usepackage{jheppub}
\usepackage{amsmath,amssymb,mathtools,mathrsfs}
\usepackage{comment}
\usepackage{tikz}
\usetikzlibrary{decorations.pathmorphing}

\title{\Large Celestial models for four-dimensional gravities: correlators to amplitudes}
\hypersetup{pdftitle={Celestial models for four-dimensional gravities: correlators to amplitudes}}
\author{Nirmal Ghorai, Partha Paul and Nemani V. Suryanarayana}
\affiliation[]{The Institute of Mathematical Sciences, \\ IV Cross Road, CIT Campus, Taramani, Chennai 600113, India. \\ \&}
\affiliation[]{Homi Bhabha National Institute, \\ Training School Complex, Anushakti Nagar, Mumbai 400094, India. \\ }
\emailAdd{nirmalg@imsc.res.in}
\emailAdd{pl.partha13@gmail.com}
\emailAdd{nemani@imsc.res.in}

\abstract{We provide celestial holographic prescriptions to compute tree-level MHV graviton amplitudes from the correlation functions of 2-dimensional chiral free-field CFT models for three different 4-dimensional gravitational theories: the Berkovits-Witten conformal gravity, pure Einstein gravity and a chiral dilaton gravity. In each of these theories we explicitly show that at the four-point level the correlators of our celestial dual operators exactly reproduce the Mellin-transformed bulk amplitudes. We propose that these free field celestial CFT models can serve as good starting points towards understanding these holographies better.}

\begin{document}
\maketitle

%
\section{Introduction}\label{introduction}
%
A central aim of celestial holography is to identify a two-dimensional conformal field theory on the celestial sphere whose correlation functions encode the scattering amplitudes of a four-dimensional gravitational theory in asymptotically flat spacetime. For massless particles, the dictionary developed so far is simple: the bulk energy ($\omega$) is associated with the conformal dimension ($\Delta$) of a primary operator, the momentum direction fixes its insertion point on the celestial sphere, and the helicity ($\sigma$) becomes its two-dimensional spin. The correlation functions on the celestial sphere are related to the bulk scattering amplitudes by a Mellin transform~\cite{Pasterski:2017kqt},
\begin{equation}
  \widetilde{\mathcal{A}}\big(\{\Delta_i, z_i,\bar z_i, \sigma_i,\varepsilon_i\}\big)
  =
  \left(
    \prod_{i=1}^{n}\int_0^\infty d\omega_i\,\omega_i^{\Delta_i-1}
  \right)
  \mathcal{A}\big(\{\omega_i,z_i,\bar z_i, \sigma_i,\varepsilon_i\}\big)\,,
\end{equation}
where one uses the following parameterization for the massless momentum:
\begin{equation}
  p^\mu = \varepsilon\,\omega\,q^\mu(z,\bar z), \qquad
  q^\mu(z,\bar z)
  = \frac{1}{2}\big(1+z\bar z,\; z+\bar z,\; -i(z-\bar z),\; 1-z\bar z\big).
\end{equation}
Here, $(z, \bar z)$ denotes a point on the celestial sphere, and $\varepsilon=\pm 1$ for an outgoing/incoming particle.  The object $\widetilde{\mathcal{A}}\big(\{\Delta_i,z_i,\bar z_i, \sigma_i,\varepsilon_i\}\big)$ is called the celestial amplitude or celestial correlator. 

The Lorentz group acts on the celestial sphere as the group of global
conformal transformations, $z\mapsto(az+b)/(cz+d)$ with $ad-bc=1$, and
rescales the energy parameter as $\omega\mapsto|cz+d|^2\omega$. A Mellin
transform in each external $\omega_i$ diagonalizes these rescalings and
defines the celestial amplitude. Under Lorentz transformations, the
celestial amplitude then transforms as a two-dimensional correlator of
conformal primary operators~\cite{Pasterski:2017kqt, Pasterski:2017ylz}.

In the celestial basis, soft theorems take the form of Ward identities that relate the infrared behaviour of scattering amplitudes to the asymptotic symmetries of the bulk theory. For a positive-helicity soft graviton, Weinberg's leading soft theorem~\cite{Weinberg:1965nx} is reproduced by the Ward identity for two holomorphic supertranslation currents~\cite{He:2014laa,Banerjee:2020zlg}. At tree level, the subleading soft graviton theorem~\cite{Cachazo:2014fwa} also yields Ward identities for three holomorphic currents that generate a chiral $\mathfrak{sl}(2,\mathbb{R})_k$ current algebra~\cite{Banerjee:2020zlg}. Together with a holomorphic stress tensor \(T(z)\), this algebra was shown to appear as the asymptotic symmetry algebra of perturbative Einstein gravity~\cite{Banerjee:2021Virasoro,Gupta:2021Chiral}, and is known as the chiral $\mathfrak{bms}_4$ algebra. As we have shown in our earlier works \cite{Ghorai:2025cg,Ghorai:2026qaj}, the same algebra also arises from the Ward identities of the leading and subleading positive-helicity soft graviton theorems of the Berkovits-Witten conformal gravity~\cite{BerkovitsWitten}, although its realization differs from that in Einstein gravity.

This raises a natural question: can one construct a two-dimensional conformal field theory model on the celestial sphere, based on these symmetry algebras, that reproduces four-dimensional bulk scattering amplitudes? In our earlier paper~\cite{Ghorai:2026qaj}, we initiated this analysis for the Berkovits-Witten conformal gravity and developed a free-field model that reproduces the OPE structure between primary operators expected from the bulk collinear singularities of conformal gravity amplitudes. Here, we go one step further and, seek to reconstruct the full correlation functions from the celestial CFT and match them with the relevant bulk amplitudes. Towards this we introduce a simpler free field realization of the chiral $\mathfrak{bms}_4$ algebra (than those in \cite{Ghorai:2026qaj}) and using that we construct vertex operators that admit the right soft limits and the OPE for the BW conformal gravity. We compute their correlation functions and
show that the Mellin transforms of the
bulk tree-level MHV graviton amplitudes of the BW conformal gravity can be recovered.\footnote{It must be noted that two-dimensional free-field models that compute the MHV amplitudes of Yang--Mills theory have been developed previously~\cite{Nair:1988bq,Bu:2022Wilson,Melton:2024mhv}, and twistor models that compute the scattering amplitudes of bulk Einstein gravity are also known~\cite{Skinner:2013xp,Adamo:2021bej}. A different construction of the tree-level MHV graviton amplitudes,
based on Liouville theory, a level-one $SO(N)$ current algebra and
free fermions in a large-$N$ semiclassical limit, was given
in~\cite{Mol:2024ho}.} In particular, we compute the 4-point correlation functions of these graviton primary operators explicitly. 
The free fields involved in this context is a pair of first-order commuting chiral $(\beta, \gamma)$ systems with conformal weights $(\frac{3}{2}, -\frac{1}{2})$ and one set of first-order anti-commuting chiral $(\rho, \eta)$ system with dimensions $(\frac{5}{2}, - \frac{3}{2})$. Since our free fields have zero-modes on the sphere, the correlation functions are obtained by integrating over these zero modes. We show that the resulting correlators match the corresponding Mellin-transformed bulk scattering amplitudes. 

Furthermore, going beyond the BW conformal gravity, we present similar results for two more theories including Einstein gravity. The case of pure Einstein gravity MHV sector requires an additional pair of free first-order anti-commuting $(b,c)$ systems with conformal weights $(\frac{1}{2}, \frac{1}{2})$ and one chiral scalar $\varphi$. We spell out the prescription, which differs qualitatively from the BW conformal gravity case, for constructing the celestial dual operators for gravitons of both helicities.

The second Einstein type theories we have studied here is an Einstein gravity coupled chirally to a dilaton, in which we compute the tree-level MHV graviton amplitudes involving one scalar, using the standard techniques in spinor helicity formulation. In particular, we compute such four- and five-point amplitudes. The five-point amplitude, with one on-shell dilaton and four gravitons, can be written in terms of a $2\times2$ minor of the Hodges' matrix as in the MHV amplitudes of pure Einstein gravity. Guided by this result, we propose an expression for the tree-level $n$-point MHV graviton amplitude at first order in the background of the dilaton. We show that one of our free-field models can successfully reconstruct these graviton amplitudes as well. 

This matching gives an intrinsic two-dimensional description of the tree-level MHV sector of each of these theories. For conformal gravity and pure Einstein gravity,
we use the graviton operators of each theory to compute the singular
terms in the \(G^+G^+\) and \(G^+G^-\) OPEs. In the appendices, we
show that these terms agree with the collinear limits of the
corresponding bulk amplitudes \cite{Ghorai:2025cg, Pate:2019lpp,Fotopoulos:2019eb,Banerjee:2020bs,Banerjee:2020zlg,Ebert:2020dc}. Since our free-field models have no parameters that
count bulk loops, we have restricted our analysis to the tree-level MHV sectors.

The rest of the paper is organised as follows. Sections~\ref{conformal_mvh_amp}
and~\ref{mhv_einstein gravity} treat BW conformal gravity and pure
Einstein gravity, respectively. Section~\ref{lagrangian_dilaton_bg} gives the bulk calculation in the
dilaton background, and section~\ref{sec:celestial-dual} constructs the
corresponding celestial correlators.  Appendix~\ref{spector_zero_modes} contains details of  the \(\eta\) zero-mode
integral and the projected \(\beta\gamma\) propagator.
Appendix~\ref{app:soft-algebra} discusses the soft theorems and asymptotic
symmetries of BW conformal and pure Einstein gravities. There we also demonstrate how our free field theory dual of the pure Einstein gravity admits currents satisfying the full chiral $w_{1+\infty}$ algebra~\cite{Guevara:2021abz,Strominger:2021mtt}.
 Appendix~\ref{app:weyl-duality}
derives the three-point amplitudes from the chiral interaction in the dilaton gravity Lagrangian, and
appendix~\ref{app:hodges} expresses the five-point amplitude in terms
of the graviton Hodges' matrix.

%
\section{MHV amplitudes in BW conformal gravity from celestial correlators}\label{conformal_mvh_amp}

In our earlier works~\cite{Ghorai:2025cg,Ghorai:2026qaj}, we considered the Berkovits--Witten (BW) theory, a superconformal gravity whose field content arises from a specific twistor string theory, to understand its celestial holographic dual.

In addition to diffeomorphisms, the BW conformal gravity theory is
invariant under local Weyl rescalings of the metric. Its graviton
kinetic term contains four derivatives, so the propagator falls off as
\(1/(p^2)^2\) . This faster fall-off improves the
ultraviolet power counting compared with Einstein gravity, where the
propagator falls off as \(1/p^2\).
We consider the non-minimal \(\mathcal{N}=4\) conformal supergravity
theory whose tree-level MHV amplitudes were computed in~\cite{BerkovitsWitten,Johansson:2017srf,Johansson:2018ues}. Although its spectrum
contains ghost modes, we restrict the external states to gravitons and
the complex scalar \(\Phi\), following~\cite{Ghorai:2025cg}. The real
and imaginary parts of \(\Phi\) are the dilaton and the axion,
respectively. The scalar couples to gravity through terms quadratic in
the Weyl tensor.
In an $n$-point MHV amplitude, we take legs \(1\) and \(2\) to be negative-helicity gravitons. 
We label the scalars legs by \(3,\ldots,r\) and take all remaining legs to be
positive-helicity gravitons. Suppressing the overall factor of \(i\),
this tree-level amplitude is given
by~\cite{BerkovitsWitten,Johansson:2017srf,Johansson:2018ues}
\begin{equation}
\begin{gathered}
M_{n}\bigl(1^{-},2^{-},3_{\Phi},\ldots,r_{\Phi},
(r+1)^{+},\ldots, n^{+}\bigr) \\
= (-1)^{n}  \langle 12\rangle^{4}
\prod_{j=r+1}^{n}
\left(
\sum_{k=1,\,k\neq j}^{n}
\frac{[jk]\langle1k\rangle\langle 2k\rangle}{\langle jk\rangle\langle 1j\rangle\langle 2j\rangle}
\right)\,.
\end{gathered}
\label{cg_graviton_scalar}
\end{equation}
Each positive-helicity graviton contributes one factor to the product.
For the pure-graviton amplitude, we have to set $r=2$. The terms with $k=1,2$ vanish because their numerators
contain $\langle 1 1\rangle$ or $\langle 2 2\rangle$. This gives
\begin{equation}\label{cg_graviton}
    M_n\left(1^{-},2^{-},3^{+},\ldots, n^{+}\right)=(-1)^n \langle 12\rangle^4\prod^n_{j=3}A_n(j)\,,\quad A_n(j)=\sum^n_{k=3\,,k\neq j}\frac{[jk]\langle1k\rangle\langle 2k\rangle}{\langle jk\rangle\langle 1j\rangle\langle 2j\rangle}\,.
\end{equation}
We will use the following notation and convention for the rest of this paper.
We use the all-outgoing momentum convention, so that an incoming
particle is assigned the negative of its physical four-momentum.
As in section~\ref{introduction}, we write
$p_i^\mu=\varepsilon_i\omega_i q_i^\mu$, with $\omega_i>0$,
$\varepsilon_i=+1$ for an outgoing particle and $\varepsilon_i=-1$
for an incoming particle. The labels $\pm$ denote graviton
helicities $\pm2$.
The projective spinors are
\begin{equation}
\lambda_\alpha(z)=(1,z),
\qquad
\widetilde\lambda_{\dot\alpha}(\bar z)=(1,\bar z).
\label{eq:projective-spinors}
\end{equation}
For $\omega_i>0$, the momentum spinors and their product are
\begin{equation}
\begin{gathered}
\lambda_{i\alpha}=\sqrt{\omega_i}\,\lambda_\alpha(z_i),
\qquad
\widetilde\lambda_{i\dot\alpha}
=\varepsilon_i\sqrt{\omega_i}\,\widetilde\lambda_{\dot\alpha}(\bar z_i),
\\
q_{i\alpha\dot\alpha}
=\lambda_\alpha(z_i)\widetilde\lambda_{\dot\alpha}(\bar z_i),
\qquad
p_{i\alpha\dot\alpha}
=\lambda_{i\alpha}\widetilde\lambda_{i\dot\alpha}
=\varepsilon_i\omega_i q_{i\alpha\dot\alpha}.
\end{gathered}
\label{eq:momentum-spinors}
\end{equation}
The indices are raised with $\varepsilon^{12}=\varepsilon^{\dot1\dot2}=1$.
Our bracket conventions give
\begin{equation}
\begin{aligned}
\langle ij\rangle
&=\lambda_i^\alpha\lambda_{j\alpha}
=\sqrt{\omega_i\omega_j}\,z_{ij},\\
{[ij]}
&=\widetilde\lambda_{i\dot\alpha}\widetilde\lambda_j^{\dot\alpha}
=-\varepsilon_i\varepsilon_j\sqrt{\omega_i\omega_j}\,\bar z_{ij},
\\
s_{ij}
&=(p_i+p_j)^2=\langle ij\rangle[ji]
=\varepsilon_i\varepsilon_j\omega_i\omega_j z_{ij}\bar z_{ij}\,,
\end{aligned}
\label{eq:bracket-conventions}
\end{equation}
where \(z_{ij}=z_i-z_j\) and \(\bar{z}_{ij}=\bar z_i-\bar z_j\)\,.
Throughout, we omit the overall Feynman factor $i$ from the momentum-space amplitudes.

The four-derivative kinetic term gives the graviton propagator its
$1/p^4$ behaviour. The celestial OPE of two positive-helicity gravitons
also exhibits a double pole. In the holomorphic collinear limit
$z\to w$ at fixed $\bar z-\bar w$, it contains a term proportional to
$(\bar z-\bar w)^2/(z-w)^2$. This pole reflects the higher-derivative
propagation in the bulk theory.

In \cite{Ghorai:2025cg}, we focused on a particular bosonic subsector of BW theory. We showed that the leading and subleading soft graviton expansions of those tree-level MHV amplitudes still follow as a consequence of the chiral supertranslations and chiral $\mathfrak{sl}(2,\mathbb{R})_k$ current algebra symmetries.  The leading soft graviton theorem retains Weinberg's form~\cite{Weinberg:1965nx}, while at subleading order an additional term converts a hard positive-helicity graviton into a scalar~\cite{Ghorai:2025cg}. There, we also studied the celestial OPE between different primary operators of the BW theory. To understand these results directly on the celestial sphere, in~\cite{Ghorai:2026qaj}, we used the Drinfeld--Sokolov construction to express the generators of the chiral \(\mathfrak{bms}_4\) algebra in terms of three \((\beta,\gamma)\) pairs
and three chiral scalars \(\phi(z)\). From these free fields, we constructed vertex operators for the graviton primary operator \(G^+_{\Delta}\) and the scalar primary operator \(\Phi_{\Delta}\), and recovered the OPE structure inferred from the bulk amplitude analysis. We also showed that for this theory the chiral \(\mathfrak{sl}(2,\mathbb{R})_k\) current algebra has a central term with level \(k=-1\).

Even though the results of~\cite{Ghorai:2026qaj} enabled us to make progress in coming up with a model for the potential celestial dual of BW conformal gravity, the analysis remained incomplete in two important aspects: 
\begin{enumerate}
\item  The construction of graviton vertex operators was done recursively and therefore they could only be computed in a series expansion in $\bar z$ -- though, to sufficiently high order, to recover the singular terms in their OPEs.
\item  The computation of full correlation
functions in the dual celestial CFT could not be carried out explicitly mainly due to the lack of full vertex operators and a proposal for the negative helicity graviton vertex. 
\end{enumerate}
The OPEs derived in~\cite{Ghorai:2026qaj} do capture the structure
of scattering amplitudes only in the collinear limit. However, a complete match between bulk
scattering amplitudes and boundary observables requires going beyond this limit and
computing full $n$-point correlation functions on the celestial sphere.

To overcome these issues, in this section, we use a simpler free-field representation for the chiral $\mathfrak{bms}_4$ algebra, and from there, of both
graviton helicities to compute celestial correlators in the bosonic subsector of the BW theory. We evaluate the four-graviton correlator
explicitly and show that it reproduces the Mellin transform of the
Berkovits--Witten MHV amplitude. We also give the corresponding \(n\)-point formula.

\subsection{A simpler free field realisation of chiral \texorpdfstring{$\mathfrak{bms}_4$}{bms_4}}
\label{sec:cg-free-fields}
As we noted, the chiral $\mathfrak{bms}_4$ algebra relevant for the BW conformal gravity has an $\mathfrak{sl}(2,{\mathbb R})_k$ current algebra at level $k=-1$ as a subalgebra. We now provide a simple realisation of chiral $\mathfrak{bms}_4$ using just a doublet of $(\beta,\gamma)$ systems.\footnote{This construction is motivated by the corresponding one provided by~\cite{Banerjee:2015kcx} for $\mathfrak{bms}_3$ in terms of one $(\beta, \gamma)$ system with dimensions $(2, -1)$.} In particular, we use two commuting pairs of
$(\beta_{\dot\alpha},\gamma^{\dot\alpha})$ with weights
$(\tfrac32,-\tfrac12)$ and with the OPE
\[
  \beta_{\dot\alpha}(z)\gamma^{\dot\beta}(w)
  \sim -\frac{\delta_{\dot\alpha}{}^{\dot\beta}}{z-w}.
\]
The conformal dimensions are determined by the standard stress tensor of this system,
\[
T(z) = -\frac{1}{2} :\!\partial \beta_{\dot \alpha} \gamma^{\dot \alpha}\!:  - \frac{3}{2} \, :\!\beta_{\dot\alpha} \partial \gamma^{\dot\alpha}\!: \, .
\]
The $\mathfrak{sl}(2,{\mathbb R})_k$ current algebra at level $k=-1$ can be constructed using the standard Wakimoto construction, which can be summarised by writing:
\[ 
H^0(z, \bar z) := H^0_1(z) + \bar z \, H^0_0(z) + \bar z^2 \, H^0_{-1} (z)
\]
with 
\[ H^0_1(z) = -:\!\beta_{\dot{2}} \gamma^{\dot{1}}\!:, ~~ H_0^0(z) = :\!\beta_{\dot{1}} \gamma^{\dot{1}}\!: - :\!\beta_{\dot{2}}\gamma^{\dot{2}}\!:, ~~ H_{-1}^0(z) = :\!\beta_{\dot{1}} \gamma^{\dot{2}}\!:.
\]
Furthermore, these have the right helicities ($h-\bar h =2$) expected of them being soft limits of positive helicity gravitons as they all have $h=1$ and $\bar h = -1$.\footnote{Recall that (see, for instance,~\cite{Jackiw:1990ka}) a finite dimensional representation of the $\mathfrak{sl}(2, {\mathbb R})$ algebra $[\bar L_m, \bar L_n] = (m-n) \bar L_{m+n}$ for $m=0,\pm 1$ of dimension $N+1$ is a lowest weight representation that has basis elements with $\bar L_0$ eigenvalues $\bar h = -\frac{N}{2}, -\frac{N}{2}+1, \cdots, \frac{N}{2}$. Thus the three currents $H^0_1, H^0_0, H^0_{-1}$ are the three basis with $\bar h = -1,0,1$ respectively. To make a primary that has a uniform $\bar h = -1$ we take the combination $\sum_{n=1,0,-1} \frac{H^0_n}{\bar z^{-1+n}}$, as it is standard for mode expansion in 2$d$ chiral CFT primary of dimension $-1$.} Finally, as in~\cite{Banerjee:2015kcx}, we define the chiral supertranslation generators to be 
\begin{eqnarray}
H^1_{1/2}(z) = \beta_{\dot{2}}, ~~ H^1_{-1/2}(z) = - \beta_{\dot{1}}\,,
\end{eqnarray}
which transform as a 2-dimensional representation of the global $\mathfrak{sl}(2, {\mathbb R})$ subalgebra of the current algebra. These can also be combined into
\begin{equation}
H^1(z, \bar z) := H^1_{\frac{1}{2}}(z) + \bar z \, H^1_{-\frac{1}{2}}(z) = - \beta_{\dot \alpha} \tilde \lambda^{\dot \alpha}\,,
\end{equation}
where $\tilde \lambda^{\dot \alpha} = (\bar z, -1)$. The operator $H^1(z, \bar z)$ also has helicity $h - \bar h =2$, and hence can arise in a soft limit of positive helicity gravitons.

Next we would like to construct the celestial dual vertex operators for gravitons and scalars of the BW theory using the free fields $(\beta_{\dot \alpha}, \gamma^{\dot \alpha})$ above. For this let us first note that $\gamma^{\dot \alpha}$ transform as $\bar h = - \frac{1}{2}$ representation of the $\mathfrak{sl}(2, {\mathbb R})_k$ current algebra generated by $H^0_a(z)$ above. At the same time they are primaries of $T(z)$ with $h = - \frac{1}{2}$. Therefore the combination 
\[X(z, \bar z) = \gamma^{\dot{1}}+ \bar z \gamma^{\dot{2}} :=\gamma^{\dot\alpha}(z)\widetilde\lambda_{\dot\alpha}(\bar z)\]
is a scalar operator ($h =\bar h$) with $h+\bar h = -1$. Therefore, any monomial of $X$ is a scalar primary. In particular $X^{-\Delta}$ would be a primary with $(h, \bar h) = (\frac{\Delta}{2}, \frac{\Delta}{2})$.\footnote{It is known that the operator $X^{-\Delta}$ can be made sense for any complex $\Delta$ simply by going to Schwinger parametrization : $X^{-\Delta} = \Gamma(\Delta)^{-1}\int_0^\infty d\omega\,\omega^{\Delta-1}e^{-\omega X}$.} However, we actually need operators with helicity $h-\bar h = 2$. This can be achieved by a weight-shifting type functional differential operator that replaces one power of $\gamma^{\dot \alpha}$ in $X^{-\Delta}$ with a $\beta_{\dot \alpha}$. This can be achieved in a fashion that is covariant under the $\mathfrak{sl}(2,{\mathbb R})_k$ current algebra by acting on any monomial $f[X]$ by 
\[\mathcal W_{\mathrm{CG}}[f]
  = ~:\!\beta_{\dot\alpha}\epsilon^{\dot\alpha\dot\beta}
      \partial_{\dot\beta}f\!:,
  \qquad
  \partial_{\dot\alpha}=\frac{\partial}{\partial\gamma^{\dot\alpha}} .
\]
In particular, we define
\begin{equation}
\begin{aligned}
  G^+_{\Delta_i}(i)
    &=\Gamma(\Delta_i-2)\,
      \mathcal W_{\mathrm{CG}}\!\left[X_i^{2-\Delta_i}\right],\\
  \Phi_{\Delta_i}(i)
    &=-\Gamma(\Delta_i):\!X_i^{-\Delta_i}\!:\,, 
\end{aligned}
\label{eq:cg-positive-scalar}
\end{equation}
where we use the notation ${\cal O}(z_i, \bar z_i) = {\cal O}(i)$ and define
\[
  X_i=\varepsilon_i X(z_i,\bar z_i)
     =\varepsilon_i\gamma^{\dot\alpha}(z_i)
       \widetilde\lambda_{\dot\alpha}(\bar z_i).
\]
We suppress the label $\varepsilon_i$ on the vertex operators.
Next we need to define negative helicity graviton operators. For this we need to dress any of the monomials of $X$ with an operator that has $h-\bar h =-2$. For this we introduce a spectator Grassmann-odd chiral field $\eta(z)$ with conformal weight $h = -\tfrac32$ that is a current algebra singlet ($\bar h =0$), and has a regular
self-OPE.\footnote{For appropriate assignment of conformal dimension of $\eta$ we need to add a conjugate field $\rho$ with dimension $\frac{5}{2}$ under the stress tensor $T_{\eta,\rho} = - \frac{3}{2} :\!(\partial\rho)\eta\!: - \frac{5}{2} :\!\rho \partial \eta\!:$.} We then define 
\[
 \Theta_\eta=~ :\!\eta\partial\eta:
 \]
that clearly has $(h, \bar h) = (-2,0)$ which can be used to define operators that have negative helicity. In particular, we propose to work with
\begin{equation}
  G^-_{\Delta_i}(i)
    =-C_-\,\Gamma(\Delta_i+2)
      :\!\Theta_\eta(z_i)X_i^{-\Delta_i-2}\!: \, .
\end{equation}
Next we will compute the 4-point MHV correlators of these operators using the free-field techniques, and show that they will produce the corresponding tree-level celestial MHV amplitudes of BW conformal gravity.
%
\subsection{Celestial correlators for conformal gravity MHV amplitudes}
\label{sec:cg-correlators}
To start with let us compute the four-point MHV correlator of graviton primary operators using the free-field representation. More concretely, we compute
\begin{equation}
\label{cg-4g-corr}
  \mathcal C_4^{\mathrm{CG}}
  =\bigl\langle G^-_{\Delta_1}(1)G^-_{\Delta_2}(2)
                G^+_{\Delta_3}(3)G^+_{\Delta_4}(4)\bigr\rangle .
\end{equation}
For the four-point correlator, we consider the channel $12\to34$,
with $\varepsilon_1=\varepsilon_2=-1$ and
$\varepsilon_3=\varepsilon_4=+1$.
We first evaluate the contribution from $\eta$, which appears only
in the two negative-helicity operators. On the sphere, $\eta$ has
four zero modes, and its self-OPE is regular (\(\eta(z)\,\eta(w)\,\sim\,0)\). Its contribution
therefore comes entirely from the zero-mode integral. Each insertion
of $\Theta_\eta=\, :\!\!\eta\partial\eta\!\!:$ supplies two factors that are
linear in the zero modes, so the two insertions together saturate
the integral.\footnote{The same four-zero-mode integral appeared in the context of celestial gluon amplitudes of Melton et al.~\cite{Melton:2024mhv}.} With our choice of orientation for the measure, we obtain~\cite{Bu:2022Wilson,Melton:2024mhv}
\begin{equation}\label{eq:eta_zero_mode}
    \bigl\langle\Theta_\eta(z_1)\Theta_\eta(z_2)\bigr\rangle_\eta
    =
    \int d^4\eta\,
    (\eta\partial\eta)(z_1)(\eta\partial\eta)(z_2)
    = z_{12}^4 \, .
\end{equation}
Some details of this computation 
can be found in appendix~\ref{spector_zero_modes}. 
In the energy representation, it combines with
the factor $(\omega_1\omega_2)^2$ from the two negative-helicity
legs to give $\langle12\rangle^4=(\omega_1\omega_2)^2z_{12}^4$.

Since $\partial_{\dot\beta}X_i=\varepsilon_i\widetilde\lambda_{\dot\beta}(\bar z_i)$,
we can write each positive-helicity graviton vertex in terms of $\widetilde\beta_i
=\varepsilon_i\beta_{\dot\alpha}(z_i)\widetilde\lambda^{\dot\alpha}(\bar z_i)$
as
\begin{equation}
  G^+_{\Delta_i}(i)
  =(2-\Delta_i)\Gamma(\Delta_i-2):\!\widetilde\beta_i X_i^{1-\Delta_i}\!:
  =-\Gamma(\Delta_i-1):\!\widetilde\beta_i X_i^{1-\Delta_i}\!: .
\end{equation}
Now to proceed further in the computation of the celestial correlator \eqref{cg-4g-corr}, we need the $\beta\gamma$
propagator at fixed $\gamma$ zero modes. Each component of $\gamma$
has weight $-\tfrac12$ and therefore has two zero modes on the sphere,
corresponding to the constant and linear terms in $z$. We write
$\gamma=\gamma_{\mathrm{zm}}+\gamma'$ and fix this decomposition by
requiring $\gamma'(y_1)=\gamma'(y_2)=0$ at two distinct reference
points.\footnote{For
each $\beta\gamma$ pair, the same propagator follows by inserting
$\delta(\gamma(y_1))\delta(\gamma(y_2))$ and dividing by the
two-point function of these insertions. Further details are given
in appendix~\ref{spector_zero_modes}.}

The propagator must therefore vanish when the $\gamma$ insertion
approaches either $y_1$ or $y_2$. Its pole at $z_i=z_j$ is fixed by
the $\beta\gamma$ OPE. The resulting Wick contraction is~\cite{Skinner:2013xp,Polchinski:1998rr}
\begin{equation}
    \langle\beta_{\dot\alpha}(z_i)\gamma^{\dot\beta}(z_j)\rangle
    = -\delta_{\dot\alpha}^{\dot\beta}R_{ij},
    \qquad
    R_{ij}
    = \frac{1}{z_{ij}}
      \frac{(z_j-y_1)(z_j-y_2)}{(z_i-y_1)(z_i-y_2)} .
    \label{eq:four-projected-propagator}
\end{equation}
For $i\ne j$, a single contraction differentiates $X_j^a$ once with $X_j$.
Since $\widetilde\lambda^{\dot\alpha}(\bar z_i)
\widetilde\lambda_{\dot\alpha}(\bar z_j)=\bar z_{ij}$, this gives
\[
  \bigl\langle\widetilde\beta_i X_j^a\bigr\rangle_{\mathrm{Wick}}
  =-a\,\varepsilon_i\varepsilon_j\,\bar z_{ij}R_{ij}X_j^{a-1}.
\]
One can choose $y_1$ and $y_2$ arbitrarily and cleverly. We choose $y_1 = z_1$ and $y_2 = z_2$, which makes $R_{i1}=R_{i2}=0$ for $i=3,4$, and normal ordering excludes
$j=i$. Once the contractions between $\beta_{\dot \alpha}(i)$ and $\gamma^{\dot \beta}(j)$ are carried out, we will be left with operators $X_i^{-\Delta_i}$ containing only $\gamma$'s. Therefore $X_i$ contribute only their zero-mode values ($X_i^{\rm zm}$) to the correlator. Using $\varepsilon_3\varepsilon_4=1$, the two remaining contractions are
\begin{equation}
\begin{aligned}
  \bigl\langle\widetilde\beta_3 X_4^{1-\Delta_4}\bigr\rangle_{\mathrm{Wick}}
    &=(\Delta_4-1)\bar z_{34}R_{34}(X^{\rm zm}_4)^{-\Delta_4},\\
  \bigl\langle\widetilde\beta_4 X_3^{1-\Delta_3}\bigr\rangle_{\mathrm{Wick}}
    &=(\Delta_3-1)\bar z_{43}R_{43}(X_3^{\rm zm})^{-\Delta_3}.
\end{aligned}
\end{equation}
The reference-point factors in $R_{34}$ and $R_{43}$ cancel out in the
product,
\[
  (\bar z_{34}R_{34})(\bar z_{43}R_{43})
  =\frac{\bar z_{34}\bar z_{43}}{z_{34}z_{43}}
  =\frac{\bar z_{34}^{\,2}}{z_{34}^{\,2}} .
\]
This pairing gives the double pole at $z_3=z_4$ for fixed $\bar z_{34}$.
The two minus signs from the positive-helicity vertices cancel, and
$(\Delta_j-1)\Gamma(\Delta_j-1)=\Gamma(\Delta_j)$ at each leg
$j=3,4$. 
Therefore we arrive at
\begin{equation}
  \mathcal C_{4,\mathrm{Wick}}^{\mathrm{CG}}
  =C_-^2 z_{12}^4\frac{\bar z_{34}^{\,2}}{z_{34}^{\,2}}
    \prod_{i=1}^{2}
      \Bigl[\Gamma(\Delta_i+2)(X_i^{\mathrm{zm}})^{-\Delta_i-2}\Bigr]
    \prod_{j=3}^{4}
      \Bigl[\Gamma(\Delta_j)(X_j^{\mathrm{zm}})^{-\Delta_j}\Bigr].
\label{eq:cg-mhv-fixed-modes}
\end{equation}
For each $(X_i^{\mathrm{zm}})^{-s}$ in ~\eqref{eq:cg-mhv-fixed-modes}, we use
\begin{eqnarray}
\label{schwinger}
  \Gamma(s)(X_i^{\mathrm{zm}})^{-s}
  =\int_0^\infty d\omega_i\,\omega_i^{s-1}e^{-\omega_i X_i^{\mathrm{zm}}}.
\end{eqnarray}
 The dependence on the \(\gamma\) zero modes is entirely in the exponential. We now have to integrate over these modes. As already stated above, each component of $\gamma^{\dot\alpha}$ has weight $-\tfrac12$ and
hence has two independent zero modes on the sphere. At the
$i$th insertion, we write
\begin{equation}
    \gamma_{\mathrm{zm}}^{\dot\alpha}(z)
    = \gamma_0^{\dot\alpha}+z\,\gamma_1^{\dot\alpha},
    \qquad
    X_i^{\mathrm{zm}}
    = \varepsilon_i\bigl(\gamma_0^{\dot\alpha}
            +z_i\gamma_1^{\dot\alpha}\bigr)
      \widetilde\lambda_{\dot\alpha}(\bar z_i).
    \label{eq:bg-gamma-zero-modes}
\end{equation}
The two values of $\dot\alpha$ in $(\gamma_0^{\dot\alpha}, \gamma_1^{\dot\alpha})$ give four complex coefficients in
total. The same four coefficients appear at every insertion.

Now each leg contributes a Schwinger factor $e^{-\omega_i X_i^{\mathrm{zm}}}$.
Since $\lambda_\alpha(z)=(1,z)$, we can collect the coefficients
into a matrix $\gamma^{\alpha\dot\alpha}$ whose two rows are
$\gamma_0^{\dot\alpha}$ and $\gamma_1^{\dot\alpha}$. Then
$\gamma_{\mathrm{zm}}^{\dot\alpha}(z)
=\gamma^{\alpha\dot\alpha}\lambda_\alpha(z)$.
Using $p_{i\alpha\dot\alpha}
=\varepsilon_i\omega_i\lambda_\alpha(z_i)\widetilde\lambda_{\dot\alpha}(\bar z_i)$,
we find
\[
    \sum_{i=1}^{4}\omega_i X_i^{\mathrm{zm}}
    = \gamma^{\alpha\dot\alpha}
      \sum_{i=1}^{4}p_{i\alpha\dot\alpha}
    = \gamma^{\alpha\dot\alpha}P_{\alpha\dot\alpha},
    \qquad
    P=\sum_{i=1}^{4}\varepsilon_i\omega_i q_i .
\]
Thus the product of the four Schwinger factors depends on the
zero modes through the total graviton momentum $P$.

What remains is to specify the integration contour (for the holomorphic integration) in the space
$\mathbb C^4$ of zero-mode coefficients. We choose a real
four-dimensional contour parametrised by a spacetime point
$x^\mu\in\mathbb R^{1,3}$ (as we are interested in amplitudes in the Minkowski space). We want each Schwinger factor on this
contour to give  $e^{ip_i\cdot x}$.
With our convention
$p_i\cdot x=\tfrac12 p_{i\alpha\dot\alpha}x^{\alpha\dot\alpha}$,
this fixes the parametrisation to be
\begin{equation}
    \gamma^{\alpha\dot\alpha}
    = -\frac{i}{2}x^{\alpha\dot\alpha},
    \qquad
    \sum_{i=1}^{4}\omega_i X_i^{\mathrm{zm}}=-iP\cdot x .
    \label{eq:bg-fourier-contour}
\end{equation}
The four exponentials therefore combine into a single factor
$e^{iP\cdot x}$.\footnote{For the related twistor incidence relation and the spacetime integral for momentum eigenstates, see section 5 of ref.~\cite{Adamo:2021bej}. The factor $-i/2$ in eq.~\eqref{eq:bg-fourier-contour} follows from our Fourier and spinor conventions.}

On this contour, we use the Schwinger representation~\eqref{schwinger}
with the prescription
\(X_i^{\mathrm{zm}}\to\tau-i\varepsilon_i q_i\cdot x\), where \(\tau>0\).
The factor \(e^{-\tau\omega_i}\) damps the integral at large \(\omega_i\)
for both incoming and outgoing particles. We take \(\tau\to0^+\) in the
distributional sense and suppress the regulator below.

With the normalised measure  $\frac{d^4x}{(2\pi)^4}$ on the contour~\eqref{eq:bg-fourier-contour}, one obtains\footnote{We absorb all the remaining normalisation factors into \(C_-\)}
\begin{equation}
  \left\langle e^{-\sum_{i=1}^4\omega_i X_i^{\mathrm{zm}}}
  \right\rangle_{\mathrm{zm}}
  =\int \,\frac{d^4x}{(2\pi)^4}\,e^{iP\cdot x}
  =\,\delta^{(4)}(P)\, .
\end{equation}
For the channel $12\to34$, this gives
\[
  \delta^{(4)}(P)
  =\delta^{(4)}\!\left(-\omega_1q_1-\omega_2q_2
                       +\omega_3q_3+\omega_4q_4\right),
\]
which has support at positive $\omega_i$ only when the celestial
coordinates are compatible with physical $12\to34$ scattering.
From \eqref{eq:cg-mhv-fixed-modes}, one can see that the powers appearing in \eqref{schwinger} are
$s=\Delta_i+2$ at legs 1 and 2 and $s=\Delta_i$ at legs 3 and 4.
Thus the two negative-helicity legs supply the factor
$(\omega_1\omega_2)^2$ relative to the Mellin measure.
Combining this integral with the energy weights of the four wavefunctions
gives
\begin{equation}
\begin{aligned}
\mathcal C_4^{\mathrm{CG}}
={}&C_-^2\, z_{12}^4
       \frac{\bar z_{34}^2}{z_{34}^2}
\left(\prod_{i=1}^{4}\int_0^\infty d\omega_i \right)\,
\omega_1^{\Delta_1+1}\omega_2^{\Delta_2+1}
\omega_3^{\Delta_3-1}\omega_4^{\Delta_4-1}
\,\delta^{(4)}(P).
\end{aligned}
\end{equation}
This can be rewritten as
\begin{equation}
\begin{aligned}
\mathcal C_4^{\mathrm{CG}}
={}&C_-^2\left(\prod_{i=1}^{4}\int_0^\infty d\omega_i 
  \, \omega_i^{\Delta_i-1}\right)
  \delta^{(4)}(P)\,
(\omega_1\omega_2)^2 z_{12}^4
  \frac{\bar z_{34}^2}{z_{34}^2}.
\end{aligned}
\label{eq:cg-Mellin-result}
\end{equation}
We are now ready to compare with the corresponding bulk answer. For this, let us now write down the momentum-space 4-point amplitude explicitly from \eqref{cg_graviton}. At four points, the product in \eqref{cg_graviton} contains only
$A_4(3)A_4(4)$. Their reference-spinor factors cancel, just as the
reference-point factors cancel between $R_{34}$ and $R_{43}$. Using
$\langle12\rangle^4=(\omega_1\omega_2)^2 z_{12}^4$, we obtain 
\begin{equation}\label{eq:BW-4point}
M_4^{\mathrm{BW}}(1^-,2^-,3^+,4^+)
=\,\langle12\rangle^4\frac{[34]^2}{\langle34\rangle^2}
=\,(\omega_1\omega_2)^2 z_{12}^4\frac{\bar z_{34}^2}{z_{34}^2}.
\end{equation}
Thus \eqref{eq:cg-Mellin-result} is precisely the Mellin transform of the bulk 4-point Berkovits-Witten amplitude \eqref{eq:BW-4point}, when $C_-^2=1$. 

\paragraph{The \(n\)-point correlator:}
The same Wick contractions and zero-mode integral give the $n$-point correlator. 
%
%
To reconstruct the bulk amplitude \eqref{cg_graviton_scalar}, we consider the correlator with legs \(1,2\) to be
negative-helicity graviton operators $(G^-_{\Delta_i}(i))$, legs \(3,\ldots,r\) to be scalar operators $(\Phi_{\Delta_i}(i))$, and
legs \(r+1,\ldots,n\) to be positive-helicity graviton operators $(G^+_{\Delta_i}(i))$. 
At each positive-helicity leg \(j\), the field \(\widetilde\beta_j\)
can contract with \(X_k\) at a scalar leg or at another positive-helicity
leg.  With $P=\sum_{i=1}^n\varepsilon_i\omega_i q_i$, the resultant correlator is
\begin{equation}
\label{n-point-cg}
\begin{aligned}
&\left\langle G^-_{\Delta_1}(1)G^-_{\Delta_2}(2)
  \prod_{i=3}^{r}\Phi_{\Delta_i}(i)
  \prod_{j=r+1}^{n}G^+_{\Delta_j}(j)\right\rangle \\
&\quad =
  (-1)^{r}C_-^2
  \int_0^\infty\prod_{i=1}^{n}
  \bigl(d\omega_i\,\omega_i^{\Delta_i-1}\bigr)\,
  \delta^{(4)}(P)\,\langle12\rangle^4
  \prod_{j=r+1}^{n}A_{n}(j).
\end{aligned}
\end{equation}
We absorb all the remaining normalisation factors into \(C_-\).
With this the equation \eqref{n-point-cg} again matches with that in \eqref{cg_graviton_scalar} modulo of overall normalisation. We do not keep track of the overall normalisation of the correlators, since it can be fixed by assigning an appropriate constant normalisation factor to each vertex operator.

Thus, pleasantly (and somewhat surprisingly), even our simple free field theory is capable of reconstructing the tree-level MHV amplitudes of the BW theory. Given this success, we next attempt to do the same with MHV amplitudes of Einstein-like theories (theories without Weyl invariance).

%
\section{MHV amplitudes in Einstein gravity from celestial CFT}\label{mhv_einstein gravity}
%

In the previous section, we have seen that the celestial correlators
of the graviton primary operators constructed using free fields
reproduce the tree-level MHV amplitudes of BW conformal gravity.
Given this success, we would now like to see if we can do the same
for Einstein gravity. There have been other approaches to this problem, for instance, the model in \cite{Adamo:2021bej}.

Let us first recall that the \(\mathfrak{sl}(2,\mathbb R)_k\)
current algebra in BW conformal gravity has a non-vanishing level. In
Einstein gravity, on the other hand, we expect the same current
algebra at level \(k=0\). We therefore need to modify the free-field
realisation of the currents given in section~\ref{conformal_mvh_amp}.

For this purpose, in addition to the two commuting \((\beta_{\dot \alpha},\gamma^{\dot \alpha})\) pairs,
we introduce two anti-commuting pairs
\((b_{\dot\alpha},c^{\dot\alpha})\) of conformal weights
\((\tfrac12,\tfrac12)\) with the OPE
\[
  b_{\dot\alpha}(z)c^{\dot\beta}(w)
  \sim\frac{\delta_{\dot\alpha}{}^{\dot\beta}}{z-w}\,.
\]
We keep the supertranslation currents unchanged and add a \(bc\)
term to each of the three \(\mathfrak{sl}(2,\mathbb R)_k\) currents.
In the notation of the previous section, we define
\[
  H^1_{\mathrm E}(z,\bar z)=-\widetilde\beta,\qquad
  H^0_{\mathrm E}(z,\bar z)
  ={:}\widetilde\beta X{:}+{:}\widetilde b c{:},
\]
where \(\widetilde b=b_{\dot\alpha}\widetilde\lambda^{\dot\alpha}\)
and \(c=c^{\dot\alpha}\widetilde\lambda_{\dot\alpha}\).
Here the soft graviton is outgoing.
It is easy to check that in the OPE of two \(H^0_{\mathrm E}\)'s,
the double pole coming from the \(bc\) contractions cancels the
one coming from the \(\beta\gamma\) contractions. Thus, we get
the desired \(\mathfrak{sl}(2,\mathbb R)_k\) current algebra at level \(k=0\).

We would now like to construct the graviton primary operators
whose leading and subleading soft limits give the above currents.
To see how to do this, let us recall that in the case of conformal
gravity, the leading and subleading soft graviton operators are
obtained by acting with \(\mathcal W_{\mathrm{CG}}\) on \(-X\)
and \(X^2/2\), respectively. We therefore need to add a term to
\(\mathcal W_{\mathrm{CG}}\) which when it acts on \(f=X\) gives zero, and when acting on
\(f=X^2/2\) gives \({:}\widetilde b c{:}\). Since \(X\) is
linear in \(\gamma^{\dot\alpha}\), this can be achieved by taking
two derivatives of \(f\) with respect to \(\gamma^{\dot\alpha}\).
We thus define
\[
  \mathcal W_{\mathrm E}[f]
  ={:}\beta_{\dot\alpha}\epsilon^{\dot\alpha\dot\beta}
       \partial_{\dot\beta}f{:}
   +{:}b_{\dot\alpha}\epsilon^{\dot\alpha\dot\beta}
       \partial_{\dot\rho}\partial_{\dot\beta}f\,c^{\dot\rho}{:}\,.
\]
With this definition, we have
\[
  H^1_{\mathrm E}(z,\bar z)=-\mathcal W_{\mathrm E}[X],
  \qquad
  H^0_{\mathrm E}(z,\bar z)=\frac{1}{2}\mathcal W_{\mathrm E}[X^2].
\]
Let us now replace \(\mathcal W_{\mathrm{CG}}\) by
\(\mathcal W_{\mathrm E}\) in the positive-helicity graviton
operator of the previous section and keep the negative-helicity
graviton operator unchanged. We use the definitions of \(X_i\) and
\(\widetilde\beta_i\) from section~\ref{conformal_mvh_amp} and write
\[
  \widetilde b_i=\varepsilon_i b_{\dot\alpha}(z_i)
                    \widetilde\lambda^{\dot\alpha}(\bar z_i),
  \qquad
  c_i=\varepsilon_i c^{\dot\alpha}(z_i)
                    \widetilde\lambda_{\dot\alpha}(\bar z_i).
\]
The two factors of \(\varepsilon_i\) in \({:}\widetilde b_i c_i{:}\)
cancel since \(\varepsilon_i^2=1\). The resulting graviton primary
operators are
\begin{eqnarray}
\label{einstdil-graviton-vertices}
\begin{aligned}
  G^-_{\Delta_i}(i)
  &=-C_-\,\Gamma(\Delta_i+2)
       {:}\Theta_\eta(z_i)X_i^{-\Delta_i-2}{:},\\
  G^+_{\Delta_i}(i)
  &=\Gamma(\Delta_i-2)\mathcal W_{\mathrm E}[X_i^{2-\Delta_i}]\\
  &=-\Gamma(\Delta_i-1){:}\widetilde\beta_i X_i^{1-\Delta_i}{:}
    +\Gamma(\Delta_i){:}\widetilde b_i c_i X_i^{-\Delta_i}{:}\,.
\end{aligned}
\end{eqnarray}
Using these operators, let us compute the four-point MHV correlator
\begin{equation}
  \label{eg-firstrun2}
  \bigl\langle G^-_{\Delta_1}(1)G^-_{\Delta_2}(2)
               G^+_{\Delta_3}(3)G^+_{\Delta_4}(4)\bigr\rangle .
\end{equation}
Each of the positive-helicity graviton operators at legs~3 and~4
contains two terms. Thus, on expanding their product, we get four
terms. Let us first consider the two terms in which we take the
\(\widetilde\beta\) term at one leg and the \(\widetilde b c\)
term at the other. Since the \(\beta\gamma\) and \(bc\) systems
are independent, these two terms are proportional to
\begin{equation}
\label{eg-firstrun}
\begin{aligned}
&\Big\langle
X_1^{-\Delta_1-2}X_2^{-\Delta_2-2}
{:}\widetilde\beta_3 X_3^{1-\Delta_3}{:}
X_4^{-\Delta_4}
\Big\rangle_{\beta\gamma}
\underbrace{
\big\langle{:}\widetilde b_4c_4{:}\big\rangle_{bc}
}_{=0},
\\[6pt]
&\Big\langle
X_1^{-\Delta_1-2}X_2^{-\Delta_2-2}
X_3^{-\Delta_3}
{:}\widetilde\beta_4 X_4^{1-\Delta_4}{:}
\Big\rangle_{\beta\gamma}
\underbrace{
\big\langle{:}\widetilde b_3c_3{:}\big\rangle_{bc}
}_{=0}.
\end{aligned}
\end{equation}
In the first term, the \(b,c\) fields appear only at leg~4. Since
\(\widetilde b_4\) and \(c_4\) are normal ordered, they cannot
contract with each other. Also, there are no \(b,c\) fields at
the other three legs with which they can contract. The first term
in \eqref{eg-firstrun} therefore vanishes. The same argument applies to the second term
with legs~3 and~4 interchanged.

We are thus left with two terms. In one, we have a
\(\widetilde\beta\) at both legs~3 and~4, and in the other,
we have a \(\widetilde b c\) at both legs.
Now the term containing \(\widetilde\beta_3\) and
\(\widetilde\beta_4\) is precisely the four-point correlator
that we have already computed for BW conformal gravity in
section~\ref{conformal_mvh_amp}. Let us briefly recall the
Wick contractions that led to the result~\eqref{eq:cg-Mellin-result}.

As we have seen in the previous section, the integration over the
\(\gamma\) zero modes gives the momentum-conserving delta function
\(\delta^{(4)}(P)\), where, for the channel \(12\to34\),
\[
 P=\sum_{i=1}^4\varepsilon_i\omega_i q_i
   =-\omega_1q_1-\omega_2q_2+\omega_3q_3+\omega_4q_4.
\]
For \(P=0\),
the result is independent of the choice of the two reference
points in the \(\beta\gamma\) propagator. We can therefore choose
\(y_1=z_1\) and \(y_2=z_2\). With this choice,
\(R_{i1}=R_{i2}=0\) for \(i=3,4\), so that neither
\(\widetilde\beta_3\) nor \(\widetilde\beta_4\) can contract with
\(X_1\) or \(X_2\). The only possibility is to contract
\(\widetilde\beta_3\) with \(X_4^{1-\Delta_4}\) and
\(\widetilde\beta_4\) with \(X_3^{1-\Delta_3}\). These two
contractions give the factor
\[
  (\varepsilon_3\varepsilon_4\bar z_{34}R_{34})
  (\varepsilon_4\varepsilon_3\bar z_{43}R_{43})
  =\frac{\bar z_{34}^2}{z_{34}^2}\,.
\]
Let us now look at the term containing \(\widetilde b_3c_3\)
and \(\widetilde b_4c_4\). Using
\(\langle\widetilde b_i c_j\rangle
=\varepsilon_i\varepsilon_j\bar z_{ij}/z_{ij}\), we can contract
\(\widetilde b_3\) with \(c_4\) and \(\widetilde b_4\) with
\(c_3\), giving
\[
  \bigl\langle{:}\widetilde b_3c_3{:}\,
               {:}\widetilde b_4c_4{:}\bigr\rangle_{bc}
  =-\langle\widetilde b_3c_4\rangle
     \langle\widetilde b_4c_3\rangle
  =-\frac{\bar z_{34}^2}{z_{34}^2}\,.
\]
We see that the \(bc\) contractions give exactly the same factor
as the \(\beta\gamma\) contractions, but with an opposite sign.
Further, using
\((\Delta_i-1)\Gamma(\Delta_i-1)=\Gamma(\Delta_i)\), we find
that the remaining factors at legs~3 and~4 are the same in both
terms and are given by
\[
  \Gamma(\Delta_3)\Gamma(\Delta_4)
  X_3^{-\Delta_3}X_4^{-\Delta_4}.
\]
The contributions from the two negative-helicity graviton
operators are also the same in both of the remaining terms. Thus, adding the two
contributions and carrying out the zero-mode integrations as in
the previous section, we get
\[
\begin{aligned}
 &\bigl\langle G^-_{\Delta_1}(1)G^-_{\Delta_2}(2)
               G^+_{\Delta_3}(3)G^+_{\Delta_4}(4)\bigr\rangle\\
 &\quad=C_-^2\int_0^\infty\prod_{i=1}^4
       \bigl(d\omega_i\,\omega_i^{\Delta_i-1}\bigr)
       \delta^{(4)}(P)\,\langle12\rangle^4
       \left(\frac{\bar z_{34}^2}{z_{34}^2}
            -\frac{\bar z_{34}^2}{z_{34}^2}\right)=0\,.
\end{aligned}
\]
Thus, the \(bc\) system that we introduced to cancel the central
term in the \(\mathfrak{sl}(2,\mathbb R)_k\) current algebra
also makes the four-point MHV correlator \eqref{eg-firstrun2} vanish when the total
graviton momentum is conserved.

How do we then obtain a nonzero four-point correlator? We propose 
two ways out of this impasse. 

One possibility is to keep the graviton primary operators
\(G^+_\Delta\) and \(G^-_\Delta\) as given above and break
translation invariance (so that $P=0$ need not be imposed). This is what happens when we consider
graviton scattering in a non-trivial scalar (dilaton) background. In this case, the
background can supply momentum to the gravitons, and the
integration over the \(\gamma\) zero modes gives
\(\widetilde\Phi_B(P)\) in place of \(\delta^{(4)}(P)\).
For the source-free dilaton background considered here, \(P\) can
be nonzero but must satisfy \(P^2=0\). When \(P\neq0\), the choice of
reference points in the \(\beta\gamma\) propagator becomes important.
In particular, \(\widetilde\beta_3\) and \(\widetilde\beta_4\)
can now also contract with \(X_1\) and \(X_2\). These additional
contractions give a nonzero contribution to the correlator.
We will discuss this case in detail in
sections~\ref{lagrangian_dilaton_bg} and~\ref{sec:celestial-dual}.

The other possibility is to keep the momentum-conserving delta
function and modify the graviton primary operators. It is this
possibility that we will explore in the rest of this section
for pure Einstein gravity.

As it turns out if we choose one of the positive-helicity legs to carry a different
vertex operator than above, and dress this vertex and both the negative-helicity vertices with an additional chiral scalar, we can achieve what we need. We call this positive helicity graviton `the fixed leg'. Its position on
the sphere is arbitrary, and the final correlator is independent of
which positive-helicity leg we choose. Taking leg~3 to be the fixed one, we
keep only the factor \(X_3^{2-\Delta_3}\) from the first-order fields
at that insertion. At four points, this leaves a single nonzero
contraction between \(\widetilde\beta_4\) and
\(X_3^{2-\Delta_3}\). We dress the fixed vertex and the two
negative-helicity vertices with a chiral scalar \(\varphi\). These
dressings give the fixed vertex its required conformal weight and
supply the position dependence in Hodges' formula. For \(n\)
gravitons, we use the full positive-helicity vertex at
legs~\(4,\ldots,n\). Thus the graviton operators that we make use of are
\begin{equation}
\label{eq:einstein-mhv-vertices}
\begin{aligned}
  G^-_{\Delta_i}(i)
    &=-C_-\Gamma(\Delta_i+2)
      {:}A(z_i)\Theta_\eta(z_i)X_i^{-\Delta_i-2}{:},
      && i=1,2,\\
  G^{+,\mathrm{fixed}}_{\Delta_3}(3)
    &=\Gamma(\Delta_3-2){:}B(z_3)X_3^{2-\Delta_3}{:},\\
  G^{+}_{\Delta_j}(j)
    &=\Gamma(\Delta_j-2)\mathcal W_{\rm E}
      \bigl[X_j^{2-\Delta_j}\bigr],
      && j=4,\ldots,n .
\end{aligned}
\end{equation}
Here $A$ and $B$ are constructed from a chiral free scalar field $\varphi$ whose OPEs with the other fields are regular. Its self-OPE and stress tensor are
\[
  \varphi(z)\varphi(w)\sim\log(z-w),
  \qquad
  T_\varphi=\frac12{:}(\partial\varphi)^2{:}
         +Q_{\varphi}\,\partial^2\varphi,~~Q_{\varphi}=\frac{1}{\sqrt{2}}\,.
\]
Since ${:}e^{a\varphi}{:}$ has holomorphic weight
$a^2/2-a/\sqrt{2}$, the two dressings
\[
  A(z)={:}e^{\sqrt{2}\varphi(z)}{:},
  \qquad
  B(z)={:}e^{-\sqrt{2}\varphi(z)}{:}
\]
have weights zero and two respectively. Thus $A$ preserves the weights
of the negative-helicity vertices, while $B$ augments the fixed vertex
with the required holomorphic weight
$2+(\Delta_3-2)/2=(\Delta_3+2)/2$.

We will explicitly construct the 4-point correlator first and then describe the procedure for how to generalize the result for $n$-point ones. With the fixed vertex in \eqref{eq:einstein-mhv-vertices}, leg~3
still contains $X_3^{2-\Delta_3}$ but has no $\widetilde\beta_3$ or
$bc$ term. The contraction of $\widetilde\beta_4$ with $X_3$ therefore
survives even before the dressings are included. The dressings supply
the additional factor $z_{12}^2/(z_{13}^2z_{23}^2)$ required by the
Einstein amplitude.\footnote{We want to reiterate that, in our prescription, any positive-helicity leg can be chosen in place of leg~3 in the Einstein correlator for the $n$-point amplitude, without affecting the final answer.}

Now for the 4-point MHV correlator with the third leg fixed, we have the following expression schematically: 
\[
  \mathcal C_4^{\rm E}
  =\bigl\langle
    G^-_{\Delta_1}(1)G^-_{\Delta_2}(2)
    G^{+,\mathrm{fixed}}_{\Delta_3}(3)
    G^{+}_{\Delta_4}(4)
   \bigr\rangle .
\]
We can write the explicit form of the 4th vertex as
\begin{equation}
\label{bc_bilinear01}
\begin{aligned}
G_{\Delta_4}^{+}(4)
&= (2-\Delta_4)\Gamma(\Delta_4-2)
   \Big[
      :\!\widetilde{\beta}_4 X_4^{1-\Delta_4}\!:
      +(1-\Delta_4):\!\widetilde b_4 c_4 X_4^{-\Delta_4}\!:
   \Big].
\end{aligned}
\end{equation}
Since the scalar dressings and the \(\eta\) insertions contract independently to the \(\beta\gamma\) and \(bc\) free-fields, the four-point correlator factorizes as
\begin{equation}
\label{zm}
\begin{aligned}
\mathcal C_4^{\mathrm E}
&= C_-^2
   \left[\prod_{i=1}^{2}\Gamma(\Delta_i+2)\right]
   \Gamma(\Delta_3-2)\,(2-\Delta_4)\Gamma(\Delta_4-2)
   \\[2pt]
&\quad\times
   \big\langle A(z_1)A(z_2)B(z_3)\big\rangle_{\varphi}\,
   \big\langle\Theta_\eta(z_1)\Theta_\eta(z_2)\big\rangle_{\eta}\,
   \big\langle\mathcal B_4^{\mathrm E}\big\rangle_{\mathrm{zm}} .
\end{aligned}
\end{equation}
Here \(\mathcal B_4^{\mathrm E}\) is evaluated by Wick contraction at
fixed \(\gamma\) zero modes,
\begin{equation}\label{eq:wick_einstein}
    \begin{aligned}
\mathcal B_4^{\mathrm E}
&= \Big\langle
   X_1^{-\Delta_1-2}X_2^{-\Delta_2-2}X_3^{2-\Delta_3}
   \Big[
      :\!\widetilde{\beta}_4 X_4^{1-\Delta_4}\!:
      +(1-\Delta_4):\!\widetilde b_4 c_4 X_4^{-\Delta_4}\!:
   \Big]
   \Big\rangle_{\beta\gamma,bc;\,\mathrm{Wick}} .
\end{aligned}
\end{equation}
The outer brackets \(\langle\cdot\rangle_{\mathrm{zm}}\) in~\eqref{zm} denote the
remaining integral over the \(\gamma\) zero modes. The constant part of the dressing field \(\varphi(z)\) is its zero mode,
denoted by \(\varphi_0\). Each dressing of charge \(a_i\) contributes a
factor \(e^{a_i\varphi_0}\). On the sphere, the curvature coupling gives
an additional factor \(e^{-2Q_\varphi\varphi_0}\)~\cite{DiFrancesco:1997nk}, since the sphere has Euler
characteristic two. For the three dressings \(A(z_1)\), \(A(z_2)\), and
\(B(z_3)\), the charges satisfy
\[
  a_1+a_2+a_3=\sqrt{2}+\sqrt{2}-\sqrt{2}
  =\sqrt{2}=2Q_\varphi .
\]
The exponential factors therefore cancel. The remaining integral
\(\int d\varphi_0\) is independent of the insertion points. We divide
out this common factor in defining the scalar correlator below.
The dependence on the insertion points follows from the OPE
\(\varphi(z)\varphi(w)\sim\log(z-w)\). Each pair of dressings gives a factor
\(z_{ij}^{a_i a_j}\). The pair at legs \(1\) and \(2\) gives
\(z_{12}^{2}\), while the pairs involving leg \(3\) give
\(z_{13}^{-2}\) and \(z_{23}^{-2}\). Multiplying by the factor
\(z_{12}^{4}\) from the \(\eta\) zero modes
in~\eqref{eq:eta_zero_mode}, we obtain~\cite{Skinner:2013xp,DiFrancesco:1997nk,Polchinski:1998rq}
\begin{equation}
\label{eq:einstein-mhv-dressings}
  \bigl\langle A(z_1)A(z_2)B(z_3)\bigr\rangle_\varphi
  \bigl\langle\Theta_\eta(z_1)\Theta_\eta(z_2)\bigr\rangle_\eta
  = \frac{z_{12}^{2}}{z_{13}^{2}z_{23}^{2}}\,z_{12}^{4}
  = \frac{z_{12}^{6}}{z_{13}^{2}z_{23}^{2}} .
\end{equation}
Now with all of this in hand, we want to perform the Wick contraction~\eqref{eq:wick_einstein} at fixed \(\gamma\) zero modes. With leg~3 fixed, leg~4 is the only insertion that contains the
fermionic fields \(b\) and \(c\). In its fermionic term,
\(\widetilde b_4\) and \(c_4\) occur in the same normal-ordered
product, so they cannot contract with each other. There are no \(b\)
or \(c\) fields at the other insertions to pair with them, and hence
this term has zero expectation value. The bosonic term survives
because \(\widetilde\beta_4\) can contract with \(X\) at another
insertion. By~\eqref{bc_bilinear01}, this term is
\[
  (2-\Delta_4)\Gamma(\Delta_4-2)
  {:}\widetilde\beta_4 X_4^{1-\Delta_4}{:}\, .
\]
We choose \(y_1=z_1\) and \(y_2=z_2\), as in the conformal-gravity
calculation in section~\ref{sec:cg-correlators}. With this choice, the projected propagator  gives
\[
  \bigl\langle\widetilde\beta_4 X_j^a\bigr\rangle_{\rm Wick}
  =-a\,\varepsilon_4\varepsilon_j\,\bar z_{4j}R_{4j}(X_j^{\rm zm})^{a-1},
  \qquad
  R_{4j}=\frac{z_{j1}z_{j2}}{z_{4j}z_{41}z_{42}},
  \qquad j\ne4 .
\]
Since \(R_{41}=R_{42}=0\), the only possible contraction is with
the fixed vertex at leg 3. Using \(\varepsilon_4\varepsilon_3=1\) for the
channel \(12\to34\), we obtain
\begin{equation}
\label{eq:einstein-mhv-contraction}
  \begin{aligned}
  \bigl\langle\widetilde\beta_4 X_3^{2-\Delta_3}\bigr\rangle_{\rm Wick}
  &=-(2-\Delta_3)\,\varepsilon_4\varepsilon_3
    \bar z_{43}R_{43}(X_3^{\rm zm})^{1-\Delta_3}\\
  &=-(2-\Delta_3)\,
    \frac{\bar z_{43}z_{31}z_{32}}{z_{43}z_{41}z_{42}}\,
    (X_3^{\rm zm})^{1-\Delta_3}.
  \end{aligned}
\end{equation}
Multiplying the coordinate factor \(\bar z_{43}R_{43}\) by
\eqref{eq:einstein-mhv-dressings} gives
\[
  \frac{z_{12}^{6}}{z_{13}^{2}z_{23}^{2}}\,
  \frac{\bar z_{43}z_{31}z_{32}}{z_{43}z_{41}z_{42}}
  =\frac{z_{12}^{6}\bar z_{34}}
         {z_{13}z_{14}z_{23}z_{24}z_{34}} .
\]
The remaining fields take their zero-mode values, and we obtain
\begin{equation}
\label{eq:einstein-mhv-four-wick}
\begin{aligned}
  \mathcal C_{4,\mathrm{Wick}}^{\rm E}
  ={}&-C_-^2\,\frac{z_{12}^{6}\bar z_{34}}
                       {z_{13}z_{14}z_{23}z_{24}z_{34}}
      \prod_{i=1}^{2}
        \Bigl[\Gamma(\Delta_i+2)(X_i^{\rm zm})^{-\Delta_i-2}\Bigr]
      \prod_{j=3}^{4}
        \Bigl[\Gamma(\Delta_j-1)(X_j^{\rm zm})^{1-\Delta_j}\Bigr].
\end{aligned}
\end{equation}
On the contour~\eqref{eq:bg-fourier-contour}, we have
\[
  \sum_{i=1}^4\omega_i X_i^{\mathrm{zm}}=-iP\cdot x,
  \qquad P=\sum_{i=1}^4\varepsilon_i\omega_i q_i .
\]
Performing the zero-mode integral as in the previous section, we obtain
\begin{equation}
\label{eq:einstein-mhv-four-celestial}
  \mathcal C_4^{\rm E}
  =-C_-^2
    \int_0^\infty\prod_{i=1}^{4}
      \bigl(d\omega_i\,\omega_i^{\Delta_i-1}\bigr)\,
    \delta^{(4)}(P)\,
    \frac{(\omega_1\omega_2)^2}{\omega_3\omega_4}\,
    \frac{z_{12}^{6}\bar z_{34}}{z_{13}z_{14}z_{23}z_{24}z_{34}} .
\end{equation}

%
\subsection{Comparison with the bulk tree-level MHV amplitude}
 Hodges' formula for the tree-level \(n\)-point MHV
graviton amplitude~\cite{Hodges:2011wm,Hodges:2012ym} is
\begin{equation}
\label{eq:einstein-mhv-hodges}
  M_n^{\rm E}(1^-,2^-,3^+,\ldots,n^+)
  =
  \left(\frac{\kappa}{2}\right)^{n-2}
  \frac{\langle12\rangle^8}
       {(\langle12\rangle\langle23\rangle\langle31\rangle)^2}
  \det\,\!\bigl(\phi^{123}_{123}\bigr),
\end{equation}
where we have suppressed the momentum-conserving delta function.
The entries of the Hodges matrix are
\begin{equation}\label{eq:Hodges_matrix}
    \phi_{ij}=\frac{[ij]}{\langle ij\rangle}
  \quad (i\ne j),
  \qquad
  \phi_{ii}
  =-\sum_{k\ne i}
    \frac{[ik]}{\langle ik\rangle}
    \frac{\langle\xi_1 k\rangle\langle\xi_2 k\rangle}{\langle\xi_1 i\rangle\langle\xi_2 i\rangle}.
\end{equation}
Momentum conservation makes the diagonal entries independent of the
reference spinors \(\xi_1\) and \(\xi_2\)~\cite{Hodges:2012ym}. We obtain \(\phi^{123}_{123}\) by deleting
rows and columns \(1,2,3\) from \(\phi\). At four points, only the
entry \(\phi_{44}\) remains.
For the channel \(12\to34\), eq.~\eqref{eq:bracket-conventions} gives
\([34]=-\varepsilon_3\varepsilon_4\sqrt{\omega_3\omega_4}\,\bar z_{34}
=-\sqrt{\omega_3\omega_4}\,\bar z_{34}\).
The stripped 4-point bulk amplitude in~\eqref{eq:einstein-mhv-hodges} is therefore
\[
 M_4^{\rm E}
  =-(\kappa/2)^2\frac{\langle12\rangle^6[34]}
          {\langle13\rangle\langle14\rangle\langle23\rangle
           \langle24\rangle\langle34\rangle}
  = (\kappa/2)^2\frac{(\omega_1\omega_2)^2}{\omega_3\omega_4}\,
    \frac{z_{12}^{6}\bar z_{34}}{z_{13}z_{14}z_{23}z_{24}z_{34}} .
\]
Thus~\eqref{eq:einstein-mhv-four-celestial} reproduces its Mellin
transform when \(C_-^2=-(\kappa/2)^2\). The kernel is
symmetric under \(3\leftrightarrow4\), as expected.

\paragraph{The \(n\)-point correlator:}
We keep leg 3 fixed and use the full vertex at legs \(4,\ldots,n\).
 With the vertex normalizations in
eq.~\eqref{eq:einstein-mhv-vertices}, the result is\footnote{We compute the graviton correlator using free fields
on the celestial sphere. On the contour in eq.~\eqref{eq:bg-fourier-contour},
the zero modes of \(\gamma^{\dot\alpha}\) satisfy
\(2i\,\gamma_{\mathrm{zm}}^{\dot\alpha}(z)
= x^{\alpha\dot\alpha}\lambda_\alpha(z)\).
For fixed \(x\), the right-hand side gives the coordinate
\(\mu^{\dot\alpha}\) on the corresponding line in twistor space.
Adamo, Mason and Sharma used a two-dimensional model on this line
to derive Hodges' formula for MHV gravitons~\cite{Adamo:2021bej}.}
\begin{equation}
\label{eq:einstein-mhv-n-celestial}
\begin{aligned}
 \mathcal C_n^{\rm E}
 &\equiv\left\langle
   G^-_{\Delta_1}(1)G^-_{\Delta_2}(2)
   G^{+,\mathrm{fixed}}_{\Delta_3}(3)
   \prod_{j=4}^{n}G^{+}_{\Delta_j}(j)
   \right\rangle\\
 &= C_-^2
    \int_0^\infty\prod_{i=1}^{n}
      \bigl(d\omega_i\,\omega_i^{\Delta_i-1}\bigr)\,
    \delta^{(4)}(P)\,
    \frac{\langle12\rangle^{8}\,
          \det\!\bigl(-\phi^{123}_{123}\bigr)}
         {(\langle12\rangle\langle23\rangle\langle31\rangle)^2},
    \qquad P=\sum_{i=1}^n\varepsilon_i\omega_i q_i .
\end{aligned}
\end{equation}
Thus we have succeeded in providing a prescription to recover the tree-level MHV graviton amplitudes of pure Einstein theory too in terms of correlation functions of appropriately defined graviton vertex operators constructed out of simple free-field systems. Once again we ignore the normalisation factor. 
However, the prescription involved is slightly more complicated than the one for the BW conformal gravity case of the previous section. We will be content with this analysis for now, though it will be interesting to understand how to arrive at this prescription from first principles if possible. 

Next we turn to the second possibility of evading vanishing correlation function \eqref{eg-firstrun2} of the graviton vertex operators, alluded to earlier in this section. That is to continue to work with graviton operators \eqref{einstdil-graviton-vertices} which are straightforward generalizations of the ones in the BW conformal gravity case, but break translational invariance. This motivates us to consider coupling Einstein gravity to a dilaton background.

For this, we first present a model of a dilaton chirally coupled to Einstein gravity. Our model will be one motivated by an analogous one considered in~\cite{Fan:2022celestial}, in the context of Yang-Mills. In this theory we first compute the relevant tree-level MHV graviton amplitudes in the dilaton background, before turning to reconstructing these amplitudes from our celestial correlators.

%
\section{Einstein gravity chirally coupled to a dilaton field}\label{lagrangian_dilaton_bg}
%
Motivated by the chiral dilaton coupling of \cite{Fan:2022celestial} to Yang-Mills, here we consider Einstein gravity coupled to a massless complex scalar \(\Phi\), as follows:
\begin{equation}\label{lagrangian}
\mathcal{L}
=
\sqrt{-g}\left[
-\frac{2}{\kappa^2}R
+g^{\mu\nu}\partial_\mu\Phi\,\partial_\nu\Phi^*
-\frac{\alpha}{4}
\left(\Phi W_-^2+\Phi^*W_+^2\right)
\right].
\end{equation}
Here $\kappa$ is the gravitational coupling and $\alpha$ is the
chiral coupling. We use signature $(+,-,-,-)$ and
$\varepsilon_{0123}=-1$. The Ricci tensor is defined as \(R_{\nu\sigma}=R^{\rho}_{\nu\rho\sigma}\). The chiral Weyl tensors, coupled to the complex massless scalars, are given by
\begin{equation}
{W_\pm}_{\mu\nu\rho\sigma}=\frac12(C_{\mu\nu\rho\sigma}\mp i\widetilde C_{\mu\nu\rho\sigma}),
\qquad \textnormal{where} ~~~~
\widetilde C_{\mu\nu\rho\sigma}
=\frac12\varepsilon_{\mu\nu}{}^{\alpha\beta}
C_{\alpha\beta\rho\sigma},
\end{equation}
 with $C_{\mu\nu\rho\sigma}$ being the Weyl tensor. The identity
\begin{equation*}
\varepsilon_{ab}{}^{ef}\varepsilon_{ef}{}^{gh}
=-2\left(\delta_a^g\delta_b^h-\delta_a^h\delta_b^g\right)
\end{equation*}
implies $\widetilde{\widetilde C}_{\mu\nu\rho\sigma}=-C_{\mu\nu\rho\sigma}$ and
$\widetilde {W_\pm}_{\mu\nu\rho\sigma}=\pm i {W_\pm}_{\mu\nu\rho\sigma}$. We seek the tree-level scattering amplitudes involving one scalar and several gravitons in this theory.

\subsection{Three-point amplitudes}
\label{sec:three-point-amplitudes}
We begin with the three-point amplitudes needed for the BCFW recursion
in section~\ref{bcfw_recursion}. We work with complex on-shell momenta and use
little-group scaling to fix the spinor dependence of each amplitude.
The cubic interactions in the Lagrangian determine which helicity
configurations contribute and fix their coefficients. We consider in
turn three gravitons, one graviton and two scalars, and one scalar and
two gravitons.

Throughout this section, we use the all-outgoing momentum
convention introduced in section~\ref{conformal_mvh_amp}.
The factors $\varepsilon_i$ distinguishing incoming and
outgoing particles are already incorporated into the
momentum spinors through~\eqref{eq:momentum-spinors}.

It is known that the three-point amplitudes involving massless particles of helicities $ h_1, h_2 $ and $h_3$ are given by~\cite{Elvang:2013cua}
\begin{equation}\label{holomorphic}
  M_3
=
g\,\langle12\rangle^{h_3-h_1-h_2}
\langle23\rangle^{h_1-h_2-h_3}
\langle31\rangle^{h_2-h_3-h_1}\quad\text{for}\quad
\left(\sum_i h_i<0\right).
\end{equation}
and
\begin{equation}\label{anti_holo}
    M_3
=
\bar g\,[12]^{h_1+h_2-h_3}
[23]^{h_2+h_3-h_1}
[31]^{h_3+h_1-h_2}\quad\text{for}\quad
 \left(\sum_i h_i>0\right).
\end{equation}
The Lagrangian fixes the coefficients $g$ and $\bar g$. There are three types of cubic interactions present in the Lagrangian \eqref{lagrangian}. 
The Einstein--Hilbert cubic interaction has the schematic form
\begin{equation}
\mathcal{L}_{hhh}
\sim
\kappa h\,\partial h\,\partial h\,,
\end{equation}
where we have expanded $g_{\mu\nu}=\eta_{\mu\nu}+\kappa h_{\mu\nu}$. 
The cubic scalar--scalar--graviton interaction is 
\begin{equation}
\mathcal{L}_{h\Phi\Phi^*} = \kappa\left( \frac12h\,\eta^{\mu\nu} - h^{\mu\nu}\right)\partial_\nu\Phi\,
\partial_\mu\Phi^*.
\label{eq:scalar-graviton-vertex}
\end{equation}
Finally, the chiral cubic interactions come from the last two terms of the Lagrangian \eqref{lagrangian}. We will compute all possible three-point amplitudes below.

\subsubsection{Three-graviton amplitudes}
It is well known\footnote{To get non-zero three-point amplitudes one needs to work in split signature or with complex momenta. Here we choose to work with complex momentum.} that there are two non-zero helicity configurations for 3-point amplitudes with gravitons in Einstein theory. They are given by
\begin{equation}
M_3(1^-,2^-,3^+)
=
\frac{\kappa}{2}
\frac{\langle12\rangle^6}
{\langle23\rangle^2\langle31\rangle^2}\, 
\label{eq:graviton-mmh}
\end{equation}
and
\begin{equation}
M_3(1^+,2^+,3^-)
=
\frac{\kappa}{2}
\frac{[12]^6}{[23]^2[31]^2}.
\label{eq:graviton-ppm}
\end{equation}
%
%
\subsubsection{One graviton and two scalars}

The vertex \eqref{eq:scalar-graviton-vertex} contains one \(\Phi\), one \(\Phi^*\) and one graviton.
For helicities \((0,0,-2)\), \eqref{holomorphic} tells us
\begin{equation}
M_3(1^\Phi,2^{\Phi^*},3^-)
=
\frac{\kappa}{2}
\frac{\langle23\rangle^2\langle31\rangle^2}
{\langle12\rangle^2}.
\label{eq:scalar-scalar-minus}
\end{equation}
For \((0,0,+2)\), equation~\eqref{anti_holo} gives
\begin{equation}
M_3(1^\Phi,2^{\Phi^*},3^+)
=
\frac{\kappa}{2}
\frac{[23]^2[31]^2}{[12]^2}.
\label{eq:scalar-scalar-plus}
\end{equation}
Also, from the Lagrangian \eqref{lagrangian} we can see that there is no vertex with two scalars of the same species,
\begin{equation}
M_3(\Phi,\Phi,h^\pm) = M_3(\Phi^*,\Phi^*,h^\pm) = 0.
\end{equation}

\subsubsection{One scalar and two gravitons}\label{One_scalar_two_gravitons}
The three-point amplitudes with one external state as a complex scalar and two gravitons need careful consideration. Let us start with the chiral cubic interactions in \eqref{lagrangian}, given by
\begin{equation}
\mathcal{L}_{\mathrm{chiral}}
=
-\frac{\alpha}{4}\sqrt{-g}
\left(\Phi W_-^2+\Phi^*W_+^2\right).
\end{equation}
As discussed in appendix~\ref{app:weyl-duality}, for the outgoing waves we have,
\begin{equation}
\widetilde C^{(1)}_{\mu\nu\rho\sigma}(h^-)
= -iC^{(1)}_{\mu\nu\rho\sigma}(h^-),
\qquad
\widetilde C^{(1)}_{\mu\nu\rho\sigma}(h^+)
= +iC^{(1)}_{\mu\nu\rho\sigma}(h^+).
\end{equation}
It follows that
\begin{align}
W_{-\mu\nu\rho\sigma}^{(1)}(h^-)&=C^{(1)}_{\mu\nu\rho\sigma}(h^-),
&
W_{+\mu\nu\rho\sigma}^{(1)}(h^-)&=0,
\\
W_{+\mu\nu\rho\sigma}^{(1)}(h^+)&=C^{(1)}_{\mu\nu\rho\sigma}(h^+),
&
W_{-\mu\nu\rho\sigma}^{(1)}(h^+)&=0.
\end{align}
Thus $\Phi W_-^2$ selects two negative-helicity gravitons and
$\Phi^*W_+^2$ selects two positive-helicity gravitons. The corresponding amplitudes are:
\begin{align}
M_3(1^\Phi,2^-,3^-)
=
-\frac{\alpha\kappa^2}{8}\langle23\rangle^4,
\\
M_3(1^{\Phi^*},2^+,3^+)
=
-\frac{\alpha\kappa^2}{8}[23]^4\,,
\end{align}
where the coefficients are fixed by evaluating the interaction on on-shell waves. Opposite scalar assignments and mixed graviton helicities give zero.
So, we summarize the possible non-zero 3-point amplitudes below:
\begin{equation}
    \begin{gathered}
M_3(1^-,2^-,3^+)
=
\frac{\kappa}{2}
\frac{\langle12\rangle^6}
{\langle23\rangle^2\langle31\rangle^2}\,,\quad M_3(1^+,2^+,3^-)
=
\frac{\kappa}{2}
\frac{[12]^6}{[23]^2[31]^2}\,,\\[4pt]
M_3(1^\Phi,2^{\Phi^*},3^-)
=
\frac{\kappa}{2}
\frac{\langle23\rangle^2\langle31\rangle^2}
{\langle12\rangle^2}\,,\quad  M_3(1^\Phi,2^{\Phi^*},3^+)
=
\frac{\kappa}{2}
\frac{[23]^2[31]^2}{[12]^2}\,,\\
M_3(1^\Phi,2^-,3^-)
=
-\frac{\alpha\kappa^2}{8}\langle23\rangle^4\,,\quad
M_3(1^{\Phi^*},2^+,3^+)
=
-\frac{\alpha\kappa^2}{8}[23]^4.
    \end{gathered}
\end{equation}

\subsection{BCFW recursion for higher-point amplitudes}
\label{bcfw_recursion}
Britto--Cachazo--Feng--Witten (BCFW) recursion lets us build a tree
amplitude from simpler amplitudes with fewer external particles~\cite{BCFW,CachazoSvrcek}.
One shifts the momenta of two external particles by equal and opposite
amounts so that total momentum is conserved. The shift is chosen so
that both particles stay on-shell\footnote{In 4-dimensional spacetime, the shift is implemented on angle and square spinors of two chosen momenta: \(|\hat{i}]=|i]+z|j]\,,~ |\hat{j}]=|j]\,,~ |\hat{i}\rangle=|i\rangle\,,~|\hat{j}\rangle=|j\rangle-z|i\rangle\,.\)}. The amplitude $M(z)$ then depends on a
complex parameter \(z\), and setting \(z=0\) gives the original
amplitude \(M_n(0)\). For certain values of \(z\), an internal particle
goes on-shell and its propagator develops a pole. At each pole, the
amplitude factorizes into two lower-point amplitudes, one on each side
of the internal line. If \(M_n(z)\) vanishes as \(|z|\to\infty\),
Cauchy's theorem allows one to recover \(M_n(0)\) from the residues of
\(M_n(z)/z\) at these poles. For the amplitudes considered here, we
obtain such a desired large-\(z\) behavior by shifting the negative-helicity
graviton~\(1\) and the positive-helicity graviton~\(3\) as follows,
\begin{equation}
|\hat{1}]=|1]+z|3],
\qquad
|\hat{3}\rangle=|3\rangle-z|1\rangle
\label{eq:bcfw-shift}
\end{equation}
where $z$ is the complex BCFW shift parameter. The spinors
$|1\rangle$ and $|3]$ remain fixed, so
\begin{equation*}
\hat p_1=p_1+zr,
\qquad
\hat p_3=p_3-zr,
\qquad
r_{\alpha\dot\alpha}
=
\lambda_{1\alpha}\widetilde\lambda_{3\dot\alpha}.
\end{equation*}
Since $r^2=r\cdot p_1=r\cdot p_3=0$, the shifted momenta remain
on-shell and preserve momentum conservation. For a partition of the particles into sets $L$ and
$R$, with $1\in L$ and $3\in R$, define
\begin{equation}
P_R=\sum_{i\in R}p_i,
\qquad
\hat P_R(z)=P_R-zr.
\end{equation}
The internal momentum is null at
\begin{equation}
\hat P_R(z_*)^2=0,
\qquad
z_*=\frac{P_R^2}{2P_R\cdot r}.
\end{equation}
At this pole, the amplitude factorizes into on-shell subamplitudes.
As the shifted amplitude vanishes at large complex $z$, the contour
at infinity contributes nothing~\cite{ArkaniHamedKaplan}, and
\begin{equation}
M_n
=
\sum_{\text{diagrams }I}
\widehat M_{\mathrm L}(z_I)\,
\frac{1}{{P}_I^2}\,
\widehat M_{\mathrm R}(z_I)
=
\sum_{\text{diagrams }I}
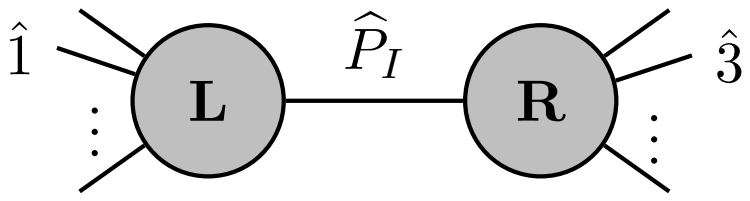
\begin{tikzpicture}[
    baseline=-0.6ex,
    line width=0.8pt,
    every node/.style={font=\small}
]
    \node[circle,draw,fill=gray!50,minimum size=1cm]
        (L) at (0,0) {$\mathbf L$};
    \node[circle,draw,fill=gray!50,minimum size=1cm]
        (R) at (2.2,0) {$\mathbf R$};

    \draw (L.east) -- node[above] {$\widehat P_I$} (R.west);

    \draw (L.145) -- (-0.85,0.6);
    \draw (L.160) -- (-1,0.35);
    \draw (L.215) -- (-0.85,-0.6);
    \node at (-0.75,-0.1) {$\vdots$};
    \node[left] at (-1,0.35) {$\hat1$};

    \draw (R.35) -- (3.05,0.6);
    \draw (R.15) -- (3.2,0.3);
    \draw (R.-35) -- (3.05,-0.6);
    \node at (2.95,-0.15) {$\vdots$};
    \node[right] at (3.2,0.3) {$\hat3$};
\end{tikzpicture}
\,.
\label{diagram}
\end{equation}
The sum runs over factorization channels and allowed internal states.
The subamplitudes are evaluated at the corresponding poles $z_I$,
while the propagators contain the unshifted invariants.\footnote{For an internal null momentum, we use the momentum-reversal convention $|-K\rangle=|K\rangle,~ |-K]=-|K]$.}
\subsubsection{Four-point amplitude with one scalar}
\label{sec:four-point}
\begin{figure}[htbp]
\centering
\begin{tikzpicture}[
    scale=0.9,
    line width=0.8pt,
    graviton/.style={
        decorate,
        decoration={snake,amplitude=0.7pt,segment length=4pt},
        double,
        double distance=0.6pt
    },
    scalar/.style={dashed},
    chiral/.style={
        rectangle,draw=red!70!black,fill=red!15,
        minimum size=7pt,inner sep=0pt
    },
    ordinary/.style={
        circle,draw,fill=black,
        minimum size=4pt,inner sep=0pt
    }
]
\begin{scope}[xshift=-3.5cm]
    \node[chiral] (LI) at (-0.8,0) {};
    \node[ordinary] (RI) at (0.8,0) {};

    \draw[graviton] (-2,1) -- (LI);
    \draw[graviton] (-2,-1) -- (LI);
    \draw[graviton] (RI) -- (2,1);
    \draw[scalar] (RI) -- (2,-1);
    \draw[scalar] (LI) -- (RI);

    \node[above left] at (-2,1) {$\hat1^-$};
    \node[below left] at (-2,-1) {$2^-$};
    \node[above right] at (2,1) {$\hat3^+$};
    \node[below right] at (2,-1) {$\Phi_q$};

    \node[above] at (-0.4,0.05) {$\Phi$};
    \node[above] at (0.4,0.05) {$\Phi^*$};
    \node[below=5pt] at (0,0)
        {$\displaystyle (s_{12})^{-1}$};

    \node at (0,-1.65) {(I) Scalar exchange};
    \node at (0,-2.2)
        {$\{\hat1,2\}\,|\,\{\hat3,q\}$};
\end{scope}

\begin{scope}[xshift=3.5cm]
    \node[chiral] (LII) at (-0.8,0) {};
    \node[ordinary] (RII) at (0.8,0) {};

    \draw[graviton] (-2,1) -- (LII);
    \draw[scalar] (-2,-1) -- (LII);
    \draw[graviton] (RII) -- (2,1);
    \draw[graviton] (RII) -- (2,-1);
    \draw[graviton] (LII) -- (RII);

    \node[above left] at (-2,1) {$\hat1^-$};
    \node[below left] at (-2,-1) {$\Phi_q$};
    \node[above right] at (2,1) {$\hat3^+$};
    \node[below right] at (2,-1) {$2^-$};

    \node[above] at (-0.4,0.1) {$-$};
    \node[above] at (0.4,0.1) {$+$};
    \node[below=5pt] at (0,0)
        {$\displaystyle (s_{1q})^{-1}$};

    \node at (0,-1.65) {~(II) Graviton exchange};
    \node at (0,-2.2)
        {$\{\hat1,q\}\,|\,\{\hat3,2\}$};
\end{scope}
\end{tikzpicture}
\caption{
BCFW channels for $M_4(\Phi_q,1^-,2^-,3^+)$ under the shift \(\hat{1}^-\) and \(\hat{3}^+\). Double wavy lines are gravitons; dashed lines are scalars.
Red squares denote the chiral vertex. Black dots denote the minimal
scalar--graviton vertex (I) or the Einstein vertex (II).
Internal labels give the outgoing states at each vertex.
}
\label{fig:four-point-bcfw}
\end{figure}
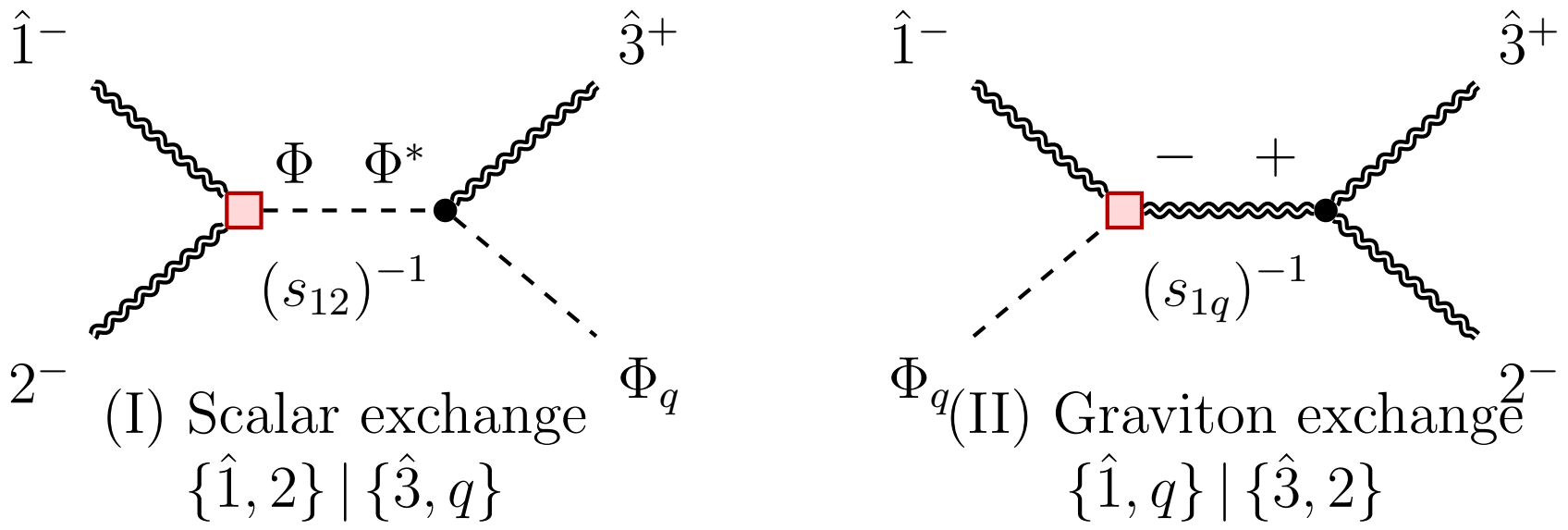

To study MHV graviton scattering in the dilaton background discussed in
section~\ref{sec:background}, we consider amplitudes with one external
scalar \(\Phi_q\) of momentum \(q\) and exactly two negative-helicity
gravitons. All remaining gravitons have positive helicity. At four
points, we apply the BCFW shift~\eqref{eq:bcfw-shift} to compute
\(M_4(\Phi_q,1^-,2^-,3^+)\) to first order in \(\alpha\).
We write
\begin{equation}
s_{ij}=(p_i+p_j)^2=\langle ij\rangle[ji],
\qquad
s_{iq}=(p_i+q)^2,
\qquad
c\equiv-\frac{\alpha\kappa^2}{8}.
\end{equation}
The cubic selection rules leave two nonzero contributions:
\begin{equation}
M_4(\Phi_q,1^-,2^-,3^+)
=
M_{\mathrm I}+M_{\mathrm{II}} \, .
\end{equation}
They correspond to scalar exchange in $s_{12}$ and graviton exchange in
$s_{1q}$, shown in figure~\ref{fig:four-point-bcfw}.

In channel~I of figure~\ref{fig:four-point-bcfw}, the gravitons \(\hat{1}^{-}\) and \(2^{-}\)
enter the left three-point subamplitude, while \(\hat{3}^{+}\) and
\(\Phi_q\) enter the right one. The exchanged scalar carries momentum
\(\hat K=\hat p_1+p_2\), so its on-shell condition \(\hat K^2=0\) gives
\begin{equation}
  [\hat{1}\,2]=[12]-z_{\mathrm I}[23]=0,
  \qquad
  z_{\mathrm I}=\frac{[12]}{[23]}.
\end{equation}
Using Schouten's identity $|\hat1]=\frac{[13]}{[23]}|2]$,
we may factorize $\hat K$ as follows, with hats on its spinors suppressed:
\begin{equation*}
|K\rangle
=
|1\rangle\frac{[13]}{[23]}+|2\rangle,
\qquad
|K]=|2].
\end{equation*}
The internal momentum is $-\hat K$ on the left and $\hat K$ on the
right. The scalar propagator joins $\Phi$ to $\Phi^*$, giving
\begin{align}
\label{MI}
M_{\mathrm I}
&=
M_3(\hat1^-,2^-,\Phi_{-\hat K})
\frac{1}{s_{12}}
M_3(\Phi^*_{\hat K},\hat3^+,\Phi_q)
\nonumber\\
&=
c\langle12\rangle^4
\frac{1}{s_{12}}
\frac{\kappa}{2}
\frac{[3K]^2[3q]^2}{[Kq]^2}
=
\frac{c\kappa}{2}
\frac{\langle12\rangle^4[23]^2[3q]^2}
{s_{12}[2q]^2}.
\end{align}
Momentum conservation contracted with $\langle1|$ and $|q]$ gives
\begin{equation*}
\langle12\rangle[2q]
+
\langle13\rangle[3q]=0,
\qquad
\frac{[3q]}{[2q]}
=
-\frac{\langle12\rangle}{\langle13\rangle}.
\end{equation*}
Substituting in \eqref{MI} gives
\begin{equation}
M_{\mathrm I}
=
\frac{c\kappa}{2}
\frac{\langle12\rangle^6[23]^2}
{\langle13\rangle^2s_{12}}.
\label{eq:four-point-channel-I}
\end{equation}
In channel~II of figure~(\ref{fig:four-point-bcfw}), \(\hat{1}^{-}\) and \(\Phi_q\) enter the
left three-point subamplitude, while \(\hat{3}^{+}\) and \(2^{-}\)
enter the right one. The exchanged graviton has negative helicity on
the left and positive helicity on the right. With \(\hat K=\hat p_1+q\),
the pole condition \(\hat K^2=0\) gives
\begin{equation}
  [\hat{1}\,q]=[1q]-z_{\mathrm{II}}[q3]=0,
  \qquad
  z_{\mathrm{II}}=\frac{[1q]}{[q3]},
  \qquad
  |\hat{1}]=\frac{[13]}{[q3]}\,|q].
\end{equation}
A convenient choice is
\begin{equation*}
|K\rangle
=
|1\rangle\frac{[13]}{[q3]}+|q\rangle
=
|2\rangle\frac{[23]}{[3q]},
\qquad
|K]=|q].
\end{equation*}
The second equality follows from momentum conservation contracted
with $|3]$. The subamplitudes are
\begin{equation}
    \begin{gathered}
        M_L
=
M_3(\Phi_q,\hat1^-,(-\hat K)^-)
=
c\langle1K\rangle^4
=
c\langle12\rangle^4
\frac{[23]^4}{[3q]^4}\,,\\
M_R
=
M_3(\hat K^+,\hat3^+,2^-)
=
\frac{\kappa}{2}
\frac{[q3]^6}{[32]^2[2q]^2}.
    \end{gathered}
\end{equation}
The momentum-reversal phase cancels. Including the propagator gives
\begin{align}
M_{\mathrm{II}}
&=
\frac{c\kappa}{2}
\frac{\langle12\rangle^4[23]^2[3q]^2}
{s_{1q}[2q]^2}
=
\frac{c\kappa}{2}
\frac{\langle12\rangle^6[23]^2}
{\langle13\rangle^2s_{1q}}.
\label{eq:four-point-channel-II}
\end{align}
Adding \eqref{eq:four-point-channel-I} and
\eqref{eq:four-point-channel-II} gives
\begin{equation*}
M_4
=
\frac{c\kappa}{2}
\frac{\langle12\rangle^6[23]^2}{\langle13\rangle^2}
\left(
\frac{1}{s_{12}}+\frac{1}{s_{1q}}
\right).
\end{equation*}
Using four-point momentum conservation, we obtain
\begin{equation}
M_4(\Phi_q,1^-,2^-,3^+)
=
-\frac{\alpha\kappa^3}{16}
\frac{\langle12\rangle^5[23][31]}
{\langle13\rangle\langle23\rangle[21]}.
\label{eq:four-point-result}
\end{equation}
An equivalent form is
\begin{equation}
M_4(\Phi_q,1^-,2^-,3^+)
=
\frac{c\kappa}{2}\langle12\rangle^4\psi_{33},
\qquad
\psi_{33}
=
-\frac{[3q]\langle1q\rangle\langle2q\rangle}
{\langle3q\rangle\langle13\rangle\langle23\rangle}.
\label{eq:four-point-determinant-form}
\end{equation}
The equivalence follows from $\langle1q\rangle[3q]=\langle12\rangle[23],~
\frac{\langle2q\rangle}{\langle3q\rangle}
=
-\frac{[31]}{[21]}.$
Equation~\eqref{eq:four-point-determinant-form} is symmetric
under $1\leftrightarrow2$.
\subsubsection{Five-point amplitude with one scalar}
\label{sec:5pt}
We apply the same shift to the five-point amplitude, working to linear order in $\alpha$. Higher-point amplitudes with a single scalar can be constructed recursively from lower-point amplitudes. Rather than pursuing the recursion explicitly, we use the structure of the lower-point results to motivate a general expression for the $n$-point amplitude in section~\ref{determinant_continuation}.

For $M_5(\Phi_q,1^-,2^-,3^+,4^+)$, the shifted momenta are
\begin{equation}
|\hat1]=|1]+z|3],
\qquad
|\hat3\rangle=|3\rangle-z|1\rangle,
\qquad
\hat p_1=p_1+zr,
\qquad
\hat p_3=p_3-zr,
\label{eq:5pt-shift}
\end{equation}
For convenience, define
\begin{equation}
\mathcal N=c\left(\frac{\kappa}{2}\right)^2\langle12\rangle^4,
\qquad c=-\frac{\alpha\kappa^2}{8}.
\label{eq:five-point-normalization}
\end{equation}
The four-point amplitude entering the recursion is
\begin{equation}
M_4(\Phi_Q,a^-,b^-,d^+)
=
-\frac{c\kappa}{2}\,
\frac{
\langle ab\rangle^4[dQ]\langle aQ\rangle\langle bQ\rangle
}{
\langle dQ\rangle\langle ad\rangle\langle bd\rangle
}.
\label{eq:5pt-M4input}
\end{equation}
The non-zero channels are
\begin{align}
M_{\rm I}
&=
M_4(\Phi_q,\hat1^-,2^-,\hat K^+)
\frac{1}{s_{34}}
M_3((-\hat K)^-,\hat3^+,4^+),
&
\hat K&=\hat p_3+p_4,
\label{eq:5pt-sew-I}
\\
M_{\rm II}
&=
M_4(\Phi_q,\hat1^-,\hat K^-,4^+)
\frac{1}{s_{23}}
M_3((-\hat K)^+,2^-,\hat3^+),
&
\hat K&=\hat p_3+p_2,
\label{eq:5pt-sew-II}
\\
M_{\rm III}
&=
M_4(\Phi_{\hat K},\hat1^-,2^-,4^+)
\frac{1}{s_{3q}}
M_3(\Phi^*_{-\hat K},\Phi_q,\hat3^+),
&
\hat K&=\hat p_3+q.
\label{eq:5pt-sew-III}
\end{align}
The remaining partitions contain one of the following amplitudes
\begin{equation}
M_4^{\mathrm{EH}}(-,+,+,+)=0,
\qquad
M_4^{\rm min}(\Phi,\Phi^*,+,+)=0,
\qquad
M_4^{(\alpha)}(\Phi,-,+,+)=0,
\end{equation}
which vanish for massless scalar legs. Thus
\begin{equation}
M_5=M_{\rm I}+M_{\rm II}+M_{\rm III}.
\label{eq:5pt-sum}
\end{equation}
\begin{figure}[t]
\centering
\tikzset{
  fivegrav/.style={
    decorate,
    decoration={snake,amplitude=0.8pt,segment length=4pt},
    double,
    double distance=0.6pt
  },
  fivescalar/.style={dashed,thick},
  fiveblob/.style={
    circle,
    draw=gray!70!black,
    fill=gray!45,
    minimum size=10pt,
    inner sep=0pt
  },
  fivevertex/.style={
    circle,
    fill=black,
    minimum size=4pt,
    inner sep=0pt
  }
}
\begin{minipage}[t]{0.32\textwidth}
\centering
\begin{tikzpicture}[scale=0.72,every node/.style={font=\small}]
  \node[fiveblob] (L) at (0,0) {};
  \node[fivevertex] (R) at (2,0) {};
  \draw[fivegrav] (L) -- (-0.9,1)
    node[above left] {$\hat1^-$};
  \draw[fivegrav] (L) -- (-0.9,-0.85)
    node[below left] {$2^-$};
  \draw[fivescalar] (L) -- (0,-1.4)
    node[below] {$\Phi_q$};
  \draw[fivegrav] (L) --
    node[above=3pt] {$+\quad-$}
    node[below=4pt] {$s_{34}^{-1}$} (R);
  \draw[fivegrav] (R) -- (2.9,1)
    node[above right] {$\hat3^+$};
  \draw[fivegrav] (R) -- (2.9,-0.85)
    node[below right] {$4^+$};
\end{tikzpicture}

\smallskip
$\mathrm{I}:\ s_{34}$
\end{minipage}
\hfill
\begin{minipage}[t]{0.32\textwidth}
\centering
\begin{tikzpicture}[scale=0.72,every node/.style={font=\small}]
  \node[fiveblob] (L) at (0,0) {};
  \node[fivevertex] (R) at (2,0) {};
  \draw[fivegrav] (L) -- (-0.9,1)
    node[above left] {$\hat1^-$};
  \draw[fivegrav] (L) -- (-0.9,-0.85)
    node[below left] {$4^+$};
  \draw[fivescalar] (L) -- (0,-1.4)
    node[below] {$\Phi_q$};
  \draw[fivegrav] (L) --
    node[above=3pt] {$-\quad+$}
    node[below=4pt] {$s_{23}^{-1}$} (R);
  \draw[fivegrav] (R) -- (2.9,1)
    node[above right] {$\hat3^+$};
  \draw[fivegrav] (R) -- (2.9,-0.85)
    node[below right] {$2^-$};
\end{tikzpicture}

\smallskip
$\mathrm{II}:\ s_{23}$
\end{minipage}
\hfill
\begin{minipage}[t]{0.32\textwidth}
\centering
\begin{tikzpicture}[scale=0.72,every node/.style={font=\small}]
  \node[fiveblob] (L) at (0,0) {};
  \node[fivevertex] (R) at (2,0) {};
  \draw[fivegrav] (L) -- (-0.9,1)
    node[above left] {$\hat1^-$};
  \draw[fivegrav] (L) -- (-0.9,-0.85)
    node[below left] {$2^-$};
  \draw[fivegrav] (L) -- (0,-1.4)
    node[below] {$4^+$};
  \draw[fivescalar] (L) --
    node[above=3pt] {$\Phi\quad\Phi^*$}
    node[below=4pt] {$s_{3q}^{-1}$} (R);
  \draw[fivegrav] (R) -- (2.9,1)
    node[above right] {$\hat3^+$};
  \draw[fivescalar] (R) -- (2.9,-0.85)
    node[below right] {$\Phi_q$};
\end{tikzpicture}

\smallskip
$\mathrm{III}:\ s_{3q}$
\end{minipage}
\caption{
BCFW channels at five points. Gray blobs denote the four-point
amplitude~\eqref{eq:5pt-M4input}. Black dots denote an Einstein vertex
(I, II) or a minimal scalar--graviton vertex (III).
Internal labels give the outgoing states at each vertex.
}
\label{fig:5pt}
\end{figure}
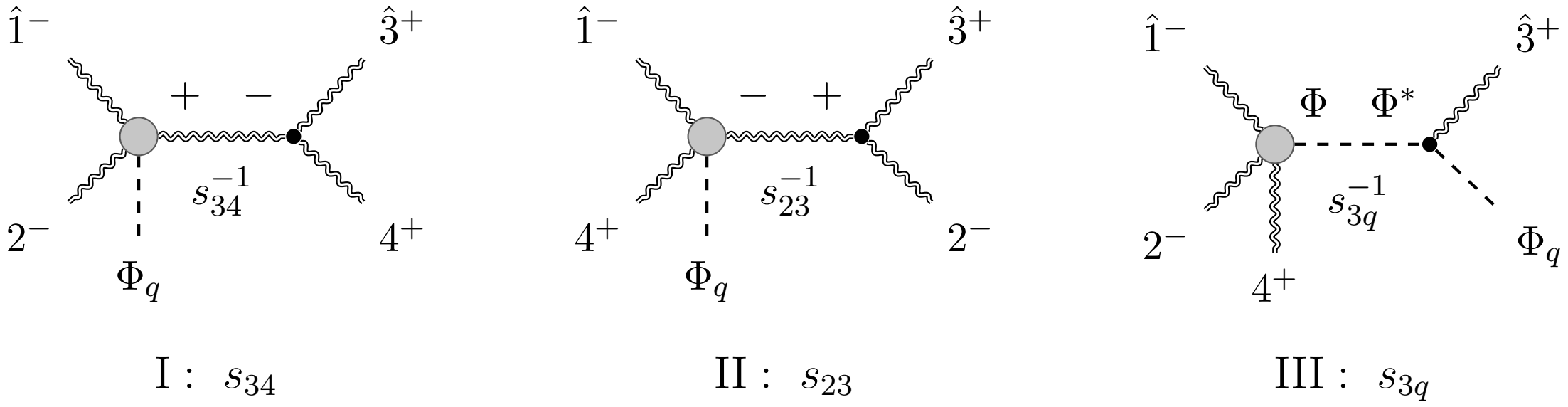
In channel~I 
the pole satisfies
\begin{equation}
\langle\hat3\,4\rangle=0,
\qquad
z_{\rm I}=\frac{\langle34\rangle}{\langle14\rangle}.
\end{equation}
Using momentum conservation and Schouten’s identity, the subamplitudes are
\begin{align}
M_L
&=
-\frac{c\kappa}{2}\,
\frac{
\langle12\rangle^4[Kq]\langle1q\rangle\langle2q\rangle
}{
\langle Kq\rangle\langle1K\rangle\langle2K\rangle
}
=
\frac{c\kappa}{2}\,
\frac{
\langle12\rangle^5[2q]\langle1q\rangle\langle2q\rangle
}{
\langle14\rangle^2\langle24\rangle\langle4q\rangle
},
\\[4pt]
M_R
&=
\frac{\kappa}{2}
\frac{[34]^6}{[4K]^2[K3]^2}
=
\frac{\kappa}{2}
\frac{[34]^2\langle14\rangle^2}{\langle13\rangle^2}.
\end{align}
Using $s_{34}=-\langle34\rangle[34]$, we obtain
\begin{equation}
M_{\rm I}
=
-\mathcal N\,
\frac{
\langle12\rangle[34][2q]\langle1q\rangle\langle2q\rangle
}{
\langle13\rangle^2\langle24\rangle
\langle34\rangle\langle4q\rangle
}.
\label{eq:5pt-MI}
\end{equation}
For channel~II we have
\begin{equation}
\langle\hat3\,2\rangle=0,
\qquad
z_{\rm II}=\frac{\langle32\rangle}{\langle12\rangle},
\qquad
|\hat3\rangle
=
\frac{\langle13\rangle}{\langle12\rangle}|2\rangle.
\end{equation}
We choose $|K\rangle=|2\rangle,\,\,
|K]=|2]+\frac{\langle13\rangle}{\langle12\rangle}|3]$,
so that $[K3]=[23],~
[K2]=\frac{\langle13\rangle}{\langle12\rangle}[32].$
The internal graviton has negative helicity on the left. Thus
\begin{align}
M_L
&=
-\frac{c\kappa}{2}\,
\frac{
\langle1K\rangle^4[4q]\langle1q\rangle\langle Kq\rangle
}{
\langle4q\rangle\langle14\rangle\langle K4\rangle
}
=
-\frac{c\kappa}{2}\,
\frac{
\langle12\rangle^4[4q]\langle1q\rangle\langle2q\rangle
}{
\langle14\rangle\langle24\rangle\langle4q\rangle
},
\\[4pt]
M_R
&=
\frac{\kappa}{2}
\frac{[3K]^6}{[K2]^2[23]^2}
=
\frac{\kappa}{2}
\frac{\langle12\rangle^2[23]^2}{\langle13\rangle^2}.
\end{align}
Multiplying by $(s_{23})^{-1}$ gives
\begin{equation}
M_{\rm II}
=
\mathcal N\,
\frac{
\langle12\rangle^2[23][4q]\langle1q\rangle\langle2q\rangle
}{
\langle13\rangle^2\langle14\rangle\langle23\rangle
\langle24\rangle\langle4q\rangle
}.
\label{eq:5pt-MII}
\end{equation}
Now the pole in  channel~III is when
\begin{equation}
\langle\hat3\,q\rangle=0,
\qquad
z_{\rm III}=\frac{\langle3q\rangle}{\langle1q\rangle},
\qquad
|\hat3\rangle
=
\frac{\langle13\rangle}{\langle1q\rangle}|q\rangle.
\end{equation}
Hence $|K\rangle=|q\rangle,~
|K]=|q]+\frac{\langle13\rangle}{\langle1q\rangle}|3]$
with $[K3]=[q3],~
[qK]=\frac{\langle13\rangle}{\langle1q\rangle}[q3].$
 Scalar exchange joins $\Phi$ on the left to $\Phi^*$ on the right, giving
\begin{align}
M_L
&=
-\frac{c\kappa}{2}\,
\frac{
\langle12\rangle^4[4K]\langle1K\rangle\langle2K\rangle
}{
\langle4K\rangle\langle14\rangle\langle24\rangle
}
=
-\frac{c\kappa}{2}\,
\frac{
\langle12\rangle^5[24]\langle2q\rangle
}{
\langle14\rangle\langle24\rangle\langle4q\rangle
},
\\[4pt]
M_R
&=
\frac{\kappa}{2}
\frac{[K3]^2[3q]^2}{[qK]^2}
=
\frac{\kappa}{2}
\frac{[3q]^2\langle1q\rangle^2}{\langle13\rangle^2}.
\end{align}
Therefore,
\begin{equation}
M_{\rm III}
=
\mathcal N\,
\frac{
\langle12\rangle[24][3q]\langle1q\rangle^2\langle2q\rangle
}{
\langle13\rangle^2\langle14\rangle\langle24\rangle
\langle3q\rangle\langle4q\rangle
}.
\label{eq:5pt-MIII}
\end{equation}
Adding \eqref{eq:5pt-MI}, \eqref{eq:5pt-MII} and \eqref{eq:5pt-MIII}, we find
\begin{equation}
M_5
=
\mathcal N\,
\frac{
\langle12\rangle\langle1q\rangle\langle2q\rangle
}{
\langle13\rangle^2\langle24\rangle\langle4q\rangle
}\left(-\frac{[34][2q]}{\langle34\rangle}
+\frac{\langle12\rangle[23][4q]}
{\langle14\rangle\langle23\rangle}
+\frac{\langle1q\rangle[24][3q]}
{\langle14\rangle\langle3q\rangle}\right)\,.
\end{equation}
Now using momentum conservation and Schouten’s identity, the above amplitude can be rewritten in a more suggestive form as\footnote{ Here we restore \(c=-\alpha\kappa^2/8\).} 
\begin{equation}
\begin{aligned}
&M_5(\Phi_q,1^-,2^-,3^+,4^+)
=
-\frac{\alpha\kappa^4}{32}\,
\frac{
\langle12\rangle^4\langle1q\rangle\langle2q\rangle
}{
\langle13\rangle\langle23\rangle
\langle14\rangle\langle24\rangle
}
\\[3pt]
&\quad\times
\left[
\frac{\langle1q\rangle\langle2q\rangle[3q][4q]}
{\langle3q\rangle\langle4q\rangle}
+
\frac{[34]}{\langle34\rangle}
\left(
\frac{\langle13\rangle\langle23\rangle[3q]}{\langle3q\rangle}
+
\frac{\langle14\rangle\langle24\rangle[4q]}{\langle4q\rangle}
\right)
\right].
\end{aligned}
\label{eq:M5-result}
\end{equation}
This result \eqref{eq:M5-result} can be written as a Hodges-type determinant~\cite{Hodges:2011wm,Hodges:2012ym,Bern:2017rjw}:
\begin{equation}
M_5(\Phi_q,1^-,2^-,3^+,4^+)
=
-\frac{\alpha\kappa^4}{32}\,
\langle12\rangle^4
\left(\psi_{33}\psi_{44}-\psi_{34}^{\,2}\right),
\label{eq:M5-det}
\end{equation}
where
\begin{equation}
\psi_{ij}=\frac{[ij]}{\langle ij\rangle}\quad(i\neq j),
\qquad
\psi_{ii}
=
-\sum_{\substack{m\in\{1,2,3,4,q\}\\m\neq i}}
\frac{[im]\langle xm\rangle\langle ym\rangle}
{\langle im\rangle\langle xi\rangle\langle yi\rangle}.
\label{eq:phi-matrix}
\end{equation}
The reference spinors $x,y$ are arbitrary, provided the denominators
are nonzero. Full five-particle momentum conservation makes $\psi_{ii}$
independent of their choice.

Choosing $x=\lambda_1$ and $y=\lambda_2$ removes the $m=1,2$ terms:
\begin{align*}
\psi_{33}
&=
-\frac{1}{\langle13\rangle\langle23\rangle}
\left(
\frac{[34]\langle14\rangle\langle24\rangle}{\langle34\rangle}
+
\frac{[3q]\langle1q\rangle\langle2q\rangle}{\langle3q\rangle}
\right),
\\
\psi_{44}
&=
-\frac{1}{\langle14\rangle\langle24\rangle}
\left(
\frac{[34]\langle13\rangle\langle23\rangle}{\langle34\rangle}
+
\frac{[4q]\langle1q\rangle\langle2q\rangle}{\langle4q\rangle}
\right).
\end{align*}
Since $\psi_{43}=\psi_{34}$,
\begin{equation}
\psi_{33}\psi_{44}-\psi_{34}^{\,2}
=
\det
\begin{pmatrix}
\psi_{33}&\psi_{34}\\
\psi_{43}&\psi_{44}
\end{pmatrix}.
\end{equation}
Substituting these entries into \eqref{eq:M5-det} reproduces
\eqref{eq:M5-result}.

%
\subsection{MHV graviton amplitude in the dilaton background}
\label{sec:background}
%
In section~\ref{bcfw_recursion}, we computed scattering amplitudes with one external
scalar. We now seek the celestial correlator for graviton scattering in
a background of the dilaton. To obtain the corresponding bulk amplitude, we
replace the external scalar state by a source-free classical background field. 
We work to first order in this background. 
The equation of motion for the scalar field is $\Box\Phi_B=0$.
We use the Fourier transformation
\begin{equation}
\widetilde F(Q)=\int d^4x\,e^{iQ\cdot x}F(x),
\qquad
F(x)=\int\frac{d^4Q}{(2\pi)^4}\,e^{-iQ\cdot x}\widetilde F(Q),
\label{eq:Fourier-convention}
\end{equation}
and choose the particular source-free solution
\begin{equation}
\widetilde\Phi_B(Q) \propto \delta(Q^2).
\label{eq:background-profile}
\end{equation}
We treat \(\Phi_B\) and \(\Phi^{\star}_B\) as independent and set $\Phi^{\star}_B = 0$ while computing the graviton amplitudes in the background field $\Phi_B$. The background supplies momentum $Q$ to the gravitons. In our all-outgoing
convention, the scalar leg therefore carries momentum $q=-Q$.
Since \eqref{eq:background-profile} has support on $Q^2=0$, we use the
on-shell tree-level amplitude $M_{n+1}(\Phi_{-Q},1^-,2^-,3^+,\ldots,n^+)$
with the overall momentum-conserving delta function removed.
Its interaction vertices carry the factors of
$\alpha$ and $\kappa$ from the Lagrangian. 

To first order in the background, we integrate this amplitude against
$\widetilde\Phi_B(Q)$, as in the background-field construction for
Yang--Mills amplitudes in~\cite{Fan:2022celestial,Casali:2022fro}.
In our all-outgoing momentum convention, the total graviton
momentum is
\[
    P^\mu=\sum_{i=1}^{n}p_i^\mu
    =\sum_{i=1}^{n}\varepsilon_i\omega_i q_i^\mu.
\]
The background supplies momentum $Q$ to the gravitons,
so that momentum conservation requires $P-Q=0$.
We therefore obtain
\begin{equation}
\begin{aligned}
M_n^{\mathrm{BG}}
={}&\int\frac{d^4Q}{(2\pi)^4}\,
\widetilde\Phi_B(Q)\,(2\pi)^4\delta^{(4)}(P-Q)
M_{n+1}(\Phi_{-Q},1^-,2^-,3^+,\ldots,n^+).
\end{aligned}
\label{eq:source_convolution}
\end{equation}
The delta function sets $Q=P$. Using \eqref{eq:background-profile}
then gives
\begin{equation}
\begin{aligned}
M_n^{\mathrm{BG}}
&=\widetilde\Phi_B(P)\,
  M_{n+1}(\Phi_{-P},1^-,2^-,3^+,\ldots,n^+)
\\
&=\mu(2\pi)^4\delta(P^2)\,
  M_{n+1}(\Phi_{-P},1^-,2^-,3^+,\ldots,n^+).
\end{aligned}
\label{eq:source_integrated}
\end{equation}
where we have chosen the proportionality constant in \eqref{eq:background-profile} to be $ \mu(2\pi)^4$.
The background allows the gravitons to carry a nonzero total momentum
$P$, with support on the null cone $P^2=0$.

\subsubsection{The determinant generalization}\label{determinant_continuation}
In pure Einstein gravity, Hodges' formula for the four-graviton MHV
amplitude involves a single entry of the Hodges' matrix. To see how this
structure changes in a dilaton background, we rewrite the five-point
BCFW amplitude with one scalar and four gravitons in terms of the four
graviton momenta alone. On the scalar mass shell, the result involves a
\(2\times2\) minor of the graviton Hodges' matrix. This form also suggests
a generalisation to \(n\) gravitons.
For four gravitons, $P=p_1+p_2+p_3+p_4$ and the scalar momentum is
$q=-P$. On the support of $\delta(P^2)$ in \eqref{eq:source_integrated},
the scalar is on shell, so we can use the five-point amplitude
$M_5(\Phi_{-P},1^-,2^-,3^+,4^+)$ computed by BCFW recursion.

To express this result in terms of graviton momenta alone, define
\begin{equation}
\phi_{ij}=\frac{[ij]}{\langle ij\rangle}\quad(i\ne j),
\qquad
\phi_{ii}=-\sum_{\substack{m=1\\m\ne i}}^n
\frac{[im]\langle\xi m\rangle^2}
     {\langle im\rangle\langle\xi i\rangle^2}.
\label{eq:graviton-Hodges-matrix}
\end{equation}
Here $\xi_\alpha$ is an undotted reference spinor used to define the
diagonal entries. 
The lowercase matrix $\psi_{ij}$ in \eqref{eq:phi-matrix}
includes the scalar leg and the matrix $\phi_{ij}$ in \eqref{eq:graviton-Hodges-matrix} contains
only gravitons. Since their total momentum is $P$, rather than zero,
the latter generally depends on $\xi$. 

As before, let $\phi^{12}_{12}$ be the matrix obtained by deleting rows and
columns $1,2$. At four gravitons, it is a $2\times2$ matrix.
Appendix~\ref{app:hodges} shows that
\begin{equation}
\left.M_5(\Phi_{-P},1^-,2^-,3^+,4^+)\right|_{P^2=0}
=c\left(\frac\kappa2\right)^2\langle12\rangle^4
\left.\det(-\phi^{12}_{12})\right|_{\xi=\lambda_P}.
\label{eq:background-null-cone-kernel}
\end{equation}
Substituting \eqref{eq:background-null-cone-kernel} into \eqref{eq:source_integrated}, we obtain
\begin{equation}
M_{4}^{\mathrm{BG}}
=-\frac{\alpha\kappa^4}{32}\,\mu(2\pi)^4
\delta(P^2)\,\langle12\rangle^4
\left.\det(-\phi^{12}_{12})\right|_{\xi=\lambda_P}.
\label{eq:background-Hodges}
\end{equation}
Here $c(\kappa/2)^2=-\alpha\kappa^4/32$.
For $n$ gravitons, an extension consistent with the computed three- and four-graviton
computations is
\begin{equation}
\begin{aligned}
M_{n}^{\mathrm{BG}}
={}&(-1)^{n-1}\frac{\alpha\kappa^2}{8}
\left(\frac\kappa2\right)^{n-2}\mu(2\pi)^4
\delta(P^2)\langle12\rangle^4
\left.\det(-\phi^{12}_{12})\right|_{\xi=\lambda_P}.
\end{aligned}
\label{eq:background-general-ansatz}
\end{equation}
where $\phi^{12}_{12}$ has size $(n-2)\times(n-2)$. The sign follows from
$\det(-\phi^{12}_{12})=(-1)^{n-2}\det\phi^{12}_{12}$ and the minus
sign in $c=-\alpha\kappa^2/8$.

\section{Celestial correlators for MHV amplitudes in the dilaton background}
\label{sec:celestial-dual}

Now in this section we show how to obtain the MHV amplitudes (\ref{eq:background-Hodges}, \ref{eq:background-general-ansatz}) from appropriate celestial correlators. As we have done for the previous two cases, we will first consider 4-point correlators and show that they reproduce the Mellin transform of the bulk MHV graviton scattering amplitudes in the dilaton background. We then give the corresponding formula for \(n\) gravitons.

We now compute the four-point MHV correlator of the graviton primary operators given in \eqref{einstdil-graviton-vertices}. We take gravitons 1 and 2
to have negative helicity and gravitons 3 and 4 to have positive
helicity. The correlator is
\begin{equation}
    \mathcal C_4^{\mathrm{BG}}
    =
    \bigl\langle
        G^-_{\Delta_1}(1)G^-_{\Delta_2}(2)
        G^+_{\Delta_3}(3)G^+_{\Delta_4}(4)
    \bigr\rangle .
\end{equation}
As in sections~\ref{conformal_mvh_amp} and~\ref{mhv_einstein gravity},
we use the all-outgoing convention \(p_i=\varepsilon_i\omega_i q_i\)
with \(\omega_i>0\). For the four-point correlator, we take
\(\varepsilon_1=\varepsilon_2=-1\) and
\(\varepsilon_3=\varepsilon_4=+1\).
We keep the signs explicit in the contractions of \(X_i\),
\(\widetilde\beta_i\), \(\widetilde b_i\) and \(c_i\).
We again consider the contribution from $\eta$ first, following the same analysis as in  section~\ref{sec:cg-correlators}, to obtain
\begin{equation}
    \bigl\langle\Theta_\eta(z_1)\Theta_\eta(z_2)\bigr\rangle_\eta
    =
    \int d^4\eta\,
    (\eta\partial\eta)(z_1)(\eta\partial\eta)(z_2)
    = z_{12}^4 .
\end{equation}
In the energy representation, it again combines with
the factor $(\omega_1\omega_2)^2$ from the two negative-helicity
legs to give $\langle12\rangle^4=(\omega_1\omega_2)^2z_{12}^4$.
Factoring out the vertex normalisations and the \(\eta\) contribution,
we can write the correlator as
\begin{equation}\label{eq:c4}
    \mathcal C_4^{\mathrm{BG}}
    =
    C_-^2 z_{12}^4
    \prod_{i=1}^{2}\Gamma(\Delta_i+2)
    \prod_{j=3}^{4}\bigl[(2-\Delta_j)\Gamma(\Delta_j-2)\bigr]
    \bigl\langle\mathcal B_4\bigr\rangle_{\mathrm{zm},\Phi_B}.
\end{equation}
We first evaluate $\mathcal B_4$ by Wick contraction, keeping the
$\gamma$ zero modes fixed. The brackets
$\langle\,\cdot\,\rangle_{\mathrm{zm},\Phi_B}$ denote the
subsequent integral over these zero modes in the dilaton background.
Explicitly,
\begin{equation}\label{b4_cg}
\begin{aligned}
    \mathcal B_4
    = \Big\langle\,
    &X_1^{-\Delta_1-2}X_2^{-\Delta_2-2}
    \left[
        :\!\tilde\beta_3 X_3^{1-\Delta_3}\!:
        +(1-\Delta_3):\!\tilde b_3 c_3 X_3^{-\Delta_3}\!:
    \right]
    \\
    &\times
    \left[
        :\!\tilde\beta_4 X_4^{1-\Delta_4}\!:
        +(1-\Delta_4):\!\tilde b_4 c_4 X_4^{-\Delta_4}\!:
    \right]
    \,\Big\rangle_{\beta\gamma,bc;\,\mathrm{Wick}} .
\end{aligned}
\end{equation}
where $\langle \cdot \rangle _{\beta\gamma,bc;\,\mathrm{Wick}}$ denotes carrying out Wick contractions among $\beta, \gamma$ and $b,c$ operators. Each positive-helicity operator contains a term with $\tilde\beta_i$
and a term of the form $\tilde b_i c_i$. The $\beta\gamma$ and
$bc$ systems are independent, so their expectation values factorise.
For example, choosing the $\tilde\beta_3$ term at leg 3 and the
$\tilde b_4c_4$ term at leg 4 gives a term proportional to 
\begin{equation}\label{eq:bc_normal_order_expectation}
    \Big\langle
        X_1^{-\Delta_1-2}X_2^{-\Delta_2-2}
        :\!\tilde\beta_3 X_3^{1-\Delta_3}\!:\,
        X_4^{-\Delta_4}
    \Big\rangle_{\beta\gamma}
    \bigl\langle:\!\tilde b_4 c_4\!:\bigr\rangle_{bc}.
\end{equation}
The last factor vanishes because normal ordering excludes a
contraction between $\tilde b_4$ and $c_4$ at the same point~\cite{DiFrancesco:1997nk,Polchinski:1998rq}.
The mixed term with legs 3 and 4 interchanged vanishes for the
same reason. Thus only two terms remain to be evaluated, one with
a $\tilde\beta$ insertion at each leg and one with a $bc$ 
at each leg.

To proceed further, we make use of \eqref{eq:four-projected-propagator}.
For the correlator in the dilaton background, we take the limit
$y_1,y_2\to y$. We write
\begin{equation}
    R_{ij}(y)
    = \frac{1}{z_{ij}}\frac{(z_j-y)^2}{(z_i-y)^2},
    \qquad
    e_{ij}=\varepsilon_i\varepsilon_j\,\bar z_{ij}R_{ij}(y).
    \label{eq:four-edge-contraction}
\end{equation}
We keep $y$ fixed while performing the Wick contractions and set
$y=z_P$ only inside the energy integral done as \eqref{schwinger}. 

We can now contract $\widetilde\beta_i$ with an arbitrary power
$X_j^a$, for $i\ne j$. Since $X_j$ is linear in $\gamma$, the
contraction differentiates $X_j^a$ once and gives
\begin{align}
    \langle\widetilde\beta_i X_j^a\rangle_{\rm Wick}
    &= a\,\varepsilon_i\varepsilon_j (X_j^{\rm zm})^{a-1}
       \varepsilon^{\dot\alpha\dot\beta}
       \widetilde\lambda_{\dot\beta}(\bar z_i)
       \widetilde\lambda_{\dot\rho}(\bar z_j)
       \langle\beta_{\dot\alpha}(z_i)\gamma^{\dot\rho}(z_j)\rangle
       \nonumber\\
    &= -a\,\varepsilon_i\varepsilon_j (X_j^{\rm zm})^{a-1}
       \bigl(
          \widetilde\lambda_{\dot\alpha}(\bar z_j)
          \varepsilon^{\dot\alpha\dot\beta}
          \widetilde\lambda_{\dot\beta}(\bar z_i)
       \bigr) R_{ij}(y)
       \nonumber\\
    &= -a\,e_{ij}(X_j^{\rm zm})^{a-1}.
    \label{eq:four-power-contraction}
\end{align}
In the last step, we used
$\widetilde\lambda_{\dot\alpha}(\bar z_j)
 \varepsilon^{\dot\alpha\dot\beta}
 \widetilde\lambda_{\dot\beta}(\bar z_i)
 =\bar z_i-\bar z_j=\bar z_{ij}$.
The same spinor contraction appears in the fermionic term.
Using the $bc$ OPE, we obtain
\begin{equation}
    \langle\widetilde b_i c_j\rangle
    = \varepsilon_i\varepsilon_j\,\frac{\bar z_{ij}}{z_{ij}} .
    \label{eq:four-bc-contraction}
\end{equation}
\paragraph{Bosonic contractions:}
Normal ordering excludes self-contractions~\cite{DiFrancesco:1997nk,Polchinski:1998rq}. The possibilities are
\begin{equation}
\widetilde\beta_3\longleftrightarrow X_1,X_2,X_4,
\qquad
\widetilde\beta_4\longleftrightarrow X_1,X_2,X_3.
\end{equation}
For the simplification of our calculation, let $T_{kl}$ denote the contribution coming from the contraction of 
$\widetilde\beta_3$ with $X_k$ and $\widetilde\beta_4$ with $X_l$. We also define 
\begin{equation}
\mathcal P_4
=X_1^{-\Delta_1-2}X_2^{-\Delta_2-2}
X_3^{1-\Delta_3}X_4^{1-\Delta_4}.
\label{eq:four-common-power}
\end{equation}
Using equation~\eqref{eq:four-power-contraction}, when $\tilde{\beta}_3, \, \tilde{\beta}_4$ are contracting with one of the negative helicity legs, we get,
\begin{equation}
\begin{aligned}
T_{12}&=(\Delta_1+2)(\Delta_2+2)
e_{31}e_{42}\frac{\mathcal P_4}{X_1X_2},
\\
T_{21}&=(\Delta_1+2)(\Delta_2+2)
e_{32}e_{41}\frac{\mathcal P_4}{X_1X_2}.
\end{aligned}
\label{eq:four-distinct-roots}
\end{equation}
and
\begin{equation}
\begin{aligned}
T_{11}&=(\Delta_1+2)(\Delta_1+3)
e_{31}e_{41}\frac{\mathcal P_4}{X_1^2},
\\
T_{22}&=(\Delta_2+2)(\Delta_2+3)
e_{32}e_{42}\frac{\mathcal P_4}{X_2^2}.
\end{aligned}
\label{eq:four-same-root}
\end{equation}
Similarly, for mixed contractions of $\tilde{\beta}_3, \, \tilde{\beta}_4$ with negative and positive helicity legs, we have,
\begin{equation}
\begin{aligned}
T_{41}&=(\Delta_4-1)(\Delta_1+2)
e_{34}e_{41}\frac{\mathcal P_4}{X_4X_1},
\\
T_{42}&=(\Delta_4-1)(\Delta_2+2)
e_{34}e_{42}\frac{\mathcal P_4}{X_4X_2}.
\end{aligned}
\label{eq:four-chains-through-four}
\end{equation}
and
\begin{equation}
\begin{aligned}
T_{13}&=(\Delta_3-1)(\Delta_1+2)
e_{31}e_{43}\frac{\mathcal P_4}{X_1X_3},
\\
T_{23}&=(\Delta_3-1)(\Delta_2+2)
e_{32}e_{43}\frac{\mathcal P_4}{X_2X_3}.
\end{aligned}
\label{eq:four-chains-through-three}
\end{equation}
The last possibility is
$\widetilde\beta_3\leftrightarrow X_4$ and $\widetilde\beta_4\leftrightarrow X_3$ giving:
\begin{equation}
T_{43}=(\Delta_3-1)(\Delta_4-1)
e_{34}e_{43}\frac{\mathcal P_4}{X_3X_4}.
\label{eq:four-bosonic-cycle}
\end{equation}

\paragraph{Fermionic contraction:} Now we are left with the purely fermionic contractions.
The only complete fermionic pairing is
$\widetilde b_3\leftrightarrow c_4$ and
$\widetilde b_4\leftrightarrow c_3$.
The signs in the two contractions cancel since
\((\varepsilon_3\varepsilon_4)^2=1\). Thus we obtain
\begin{equation}
\left\langle:\!\widetilde b_3c_3\!: ~:\!
\widetilde b_4c_4\!:\right\rangle
=-\langle\widetilde b_3c_4\rangle
\langle\widetilde b_4c_3\rangle
=-\frac{\bar z_{34}^2}{z_{34}^2}.
\end{equation}
Thus, the contribution of the term coming from the fermionic contraction in \eqref{b4_cg} is given by
\begin{equation}
\begin{aligned}
\mathcal B_4^{(bc)}
&=-(1-\Delta_3)(1-\Delta_4)
\frac{\bar z_{34}^2}{z_{34}^2}
X_1^{-\Delta_1-2}X_2^{-\Delta_2-2}
X_3^{-\Delta_3}X_4^{-\Delta_4}
\\
&=-(\Delta_3-1)(\Delta_4-1)e_{34}e_{43}
\frac{\mathcal P_4}{X_3X_4}=-T_{43}.
\end{aligned}
\label{eq:four-fermionic-cycle}
\end{equation}
With this, we can see that~\eqref{eq:four-bosonic-cycle} and~\eqref{eq:four-fermionic-cycle} cancel each other, leaving eight terms:
\begin{equation}
\mathcal B_4
=T_{11}+T_{12}+T_{21}+T_{22}
+T_{41}+T_{42}+T_{13}+T_{23}.
\label{eq:four-eight-terms}
\end{equation}
For the above choice of \(\varepsilon_i\), the sign factors in
\(T_{11},T_{12},T_{21}\) and \(T_{22}\) cancel, whereas
\(T_{41},T_{42},T_{13}\) and \(T_{23}\) each acquire a minus sign.
These signs are already included in \(e_{ij}\) in~\eqref{eq:four-edge-contraction}.
Now we can substitute the expression of \(\mathcal{B}_4\) from \eqref {eq:four-eight-terms} into the four-point correlator calculated in~\eqref{eq:c4} and after some simplifications we obtain
\begin{equation}\label{4point}
\begin{aligned}
\mathcal{C}_4^{\mathrm{BG}}
={}& C_-^2 z_{12}^4
\prod_{i=1}^{2}\Gamma(\Delta_i+2)
\prod_{j=3}^{4}\bigl[(2-\Delta_j)\Gamma(\Delta_j-2)\bigr]
\\
&\times \Biggl\langle \mathcal{P}_4 \Biggl[
  \sum_{i=1}^{2}(\Delta_i+2)(\Delta_i+3)
  \frac{e_{3i}e_{4i}}{X_i^2}
 +(\Delta_1+2)(\Delta_2+2)
  \frac{e_{31}e_{42}+e_{32}e_{41}}{X_1X_2}
\\
&\qquad
 +\sum_{i=1}^{2}\frac{\Delta_i+2}{X_i}
  \left(
    (\Delta_4-1)\frac{e_{34}e_{4i}}{X_4}
   +(\Delta_3-1)\frac{e_{43}e_{3i}}{X_3}
  \right)
\Biggr]\Biggr\rangle_{\mathrm{zm},\Phi_B},
\end{aligned}
\end{equation}
where \(\mathcal{P}_4\) is given in~\eqref{eq:four-common-power}. In the first term inside the angle bracket, both \(\widetilde{\beta}_3\) and \(\widetilde{\beta}_4\) contract with the same negative helicity leg (leg~1 or leg 2). In the second, one contracts with leg~1 and the other with leg~2. The last sum collects the four terms in which one contraction connects legs~3 and~4 and the other ends on leg~1 or~2.

  It remains to integrate over the zero modes of \(\gamma\).
As in the previous sections, we first use the Schwinger
representation~\eqref{schwinger} to rewrite the four-point
correlator~\eqref{4point} in terms of the energies \(\omega_i\).
To see how this works, let us consider the first term in
\eqref{4point}, in which both \(\widetilde\beta_3\) and
\(\widetilde\beta_4\) contract with \(X_1^{-\Delta_1-2}\).
Denoting this contribution by \(I_{11}\) and using the identity
\(\Gamma(s+1)=s\Gamma(s)\), we get \begin{equation}
\begin{aligned}
    I_{11}
    ={}& C_-^2 z_{12}^4 e_{31}e_{41}\,
         \Gamma(\Delta_1+4)X_1^{-\Delta_1-4}
        \Gamma(\Delta_2+2) X_2^{-\Delta_2-2}
         \Gamma(\Delta_3-1)X_3^{1-\Delta_3}
         \Gamma(\Delta_4-1)X_4^{1-\Delta_4}.
\end{aligned}
\end{equation}
Using the Schwinger representation, this term can be written as
\begin{equation}
    I_{11} = C_-^2 z_{12}^4 \left( \prod_{i=1}^4 \int_0^\infty d\omega_i  \right) e_{31}e_{41}  \, \left(\prod_{i=1}^{4}\omega_i^{\Delta_i-1}\right)
    (\omega_1\omega_2)^2
    \frac{\omega_1^2}{\omega_3\omega_4} e^{-\sum_{i=1}^{4}\omega_i X_i }.
\end{equation}
Other terms can also be written in the same way. Grouping them together, we get,
\begin{equation}\label{4point_final}
\begin{aligned}
\mathcal{C}_4^{\mathrm{BG}}
={}& C_-^2 z_{12}^4 \left( \prod_{i=1}^4 \int_0^\infty d\omega_i  \, \omega_i^{\Delta_i-1}\right)  \, 
    (\omega_1\omega_2)^2 \mathcal S_4
    \left\langle e^{-\sum_{i=1}^{4}\omega_i X_i^{\mathrm{zm}}}
    \right\rangle_{\mathrm{zm},\Phi_B}
\end{aligned}
\end{equation}
where $ \mathcal S_4 $ is given by
 \begin{equation}\label{eq:s4}
\begin{aligned}
   \mathcal S_4
    ={}&
    \frac{
        \omega_1^2 e_{31}e_{41}
        + \omega_1\omega_2(e_{31}e_{42}+e_{32}e_{41})
        + \omega_2^2 e_{32}e_{42}
    }{\omega_3\omega_4} \\
    &\hskip 2cm +
    \frac{e_{34}}{\omega_3}
        \bigl(\omega_1 e_{41}+\omega_2 e_{42}\bigr)
    +
    \frac{e_{43}}{\omega_4}
        \bigl(\omega_1 e_{31}+\omega_2 e_{32}\bigr).
\end{aligned}
\end{equation}
 The dependence on the zero modes of \(\gamma\) is now entirely
in the exponential. On the contour~\eqref{eq:bg-fourier-contour},
we have
\[
  \sum_{i=1}^4\omega_i X_i^{\mathrm{zm}}=-iP\cdot x,\qquad
  P=\sum_{i=1}^4\varepsilon_i\omega_i q_i
   =-\omega_1q_1-\omega_2q_2+\omega_3q_3+\omega_4q_4 .
\]
We can therefore carry out the zero-mode
integration as in the previous sections. In the presence of a
dilaton background, we weight the
integral over \(x\) by the classical field \(\Phi_B(x)\). We use $d^4x$ as the zero-mode measure and absorb its overall normalisation into $C_-$. The zero-mode integral is then the Fourier transform of the classical field evaluated at momentum $P$,
\begin{equation}
    \left\langle
        e^{-\sum_{i=1}^{4}\omega_i X_i^{\mathrm{zm}}}
    \right\rangle_{\mathrm{zm},\Phi_B}
    = \int d^4x\,\Phi_B(x)e^{iP\cdot x}
    = \widetilde\Phi_B(P).
    \label{eq:bg-zero-mode-integral}
\end{equation}
With unit weight \(\Phi_B(x)=1\), the measure \(d^4x\) gives
\((2\pi)^4\delta^{(4)}(P)\). In sections~\ref{conformal_mvh_amp}
and~\ref{mhv_einstein gravity}, we used the normalised measure
\(d^4x/(2\pi)^4\), which gives \(\delta^{(4)}(P)\).
For the source-free dilaton background of section~\ref{sec:background},
we have $\widetilde\Phi_B(P)=\mu(2\pi)^4\delta(P^2)$.
Combining the zero-mode integral with the sum $\mathcal{S}_4$ of the eight
surviving Wick contractions, we obtain
\begin{equation}
    \mathcal C_4^{\mathrm{BG}}
    =
    C_-^2
    \int_0^\infty
    \prod_{i=1}^{4}\bigl(d\omega_i\,\omega_i^{\Delta_i-1}\bigr)
    \,\widetilde\Phi_B(P)\,
    (\omega_1\omega_2)^2 z_{12}^4
    \left.\mathcal S_4(y)\right|_{y=z_P}.
    \label{eq:bg-four-point-zero-mode-result}
\end{equation}
On the support of \(\delta(P^2)\), for \(P\neq0\), we choose
\(|\xi\rangle=|\lambda_P\rangle\propto(1,z_P)\) and set \(y=z_P\).

\subsection{Comparison with the four-graviton determinant}

The common bracket convention in eq.~\eqref{eq:bracket-conventions} gives
\begin{equation}
\begin{aligned}
w_{kj}&\equiv-\left.\frac{\omega_k}{\omega_j}e_{jk}\right|_{y=z_P}=-\varepsilon_j\varepsilon_k\frac{\omega_k}{\omega_j}
  \frac{\bar z_{jk}}{z_{jk}}\frac{(z_k-z_P)^2}{(z_j-z_P)^2}
=\frac{[kj]}{\langle kj\rangle}
\frac{\langle\xi k\rangle^2}{\langle\xi j\rangle^2}.
\end{aligned}
\label{eq:four-bulk-weights}
\end{equation}
In terms of these weights, the eight terms in
\eqref{eq:s4} become
\begin{align}
\mathcal S_4={}&
w_{13}w_{14}+w_{13}w_{24}+w_{23}w_{14}+w_{23}w_{24}
+w_{43}w_{14}+w_{43}w_{24}+w_{13}w_{34}+w_{23}w_{34}
\nonumber\\
={}&(w_{13}+w_{23}+w_{43})(w_{14}+w_{24}+w_{34})-w_{43}w_{34}.
\label{eq:four-eight-weights}
\end{align}
From \eqref{eq:graviton-Hodges-matrix},
\begin{equation}
-\phi_{33}=w_{13}+w_{23}+w_{43},
\qquad
-\phi_{44}=w_{14}+w_{24}+w_{34},
\qquad
\phi_{34}\phi_{43}=w_{34}w_{43}.
\end{equation}
The Wick-contracted sum is therefore the $2\times2$ determinant
\begin{equation}
\mathcal S_4
=\phi_{33}\phi_{44}-\phi_{34}\phi_{43}
=\det(-\phi^{12}_{12}),
\end{equation}
and
\begin{equation}
\begin{aligned}
\mathcal C_4^{\mathrm{BG}}
={}&C_-^2\int_0^\infty\prod_{i=1}^4
\left(d\omega_i\,\omega_i^{\Delta_i-1}\right)
\widetilde\Phi_B(P)\langle12\rangle^4
\left.\det(-\phi^{12}_{12})\right|_{\xi=\lambda_P}.
\end{aligned}
\label{eq:four-correlator-determinant}
\end{equation}
Restoring the bulk couplings relates the correlator to the determinant expression:
\begin{equation}
\widetilde M_{4}^{\mathrm{BG}}
\equiv\int_0^\infty\prod_{i=1}^4
\left(d\omega_i\,\omega_i^{\Delta_i-1}\right)
M_{4}^{\mathrm{BG}}
=\frac{c}{C_-^2}\left(\frac\kappa2\right)^2\mathcal C_4^{\mathrm{BG}}.
\label{eq:four-bulk-matching}
\end{equation}
Using $c=-\alpha\kappa^2/8$ and
\eqref{eq:bg-zero-mode-integral}, this becomes
\begin{equation}
\widetilde M_{4}^{\mathrm{BG}}
=-\frac{\alpha\kappa^4}{32}\,\mu(2\pi)^4
\int_0^\infty\prod_{i=1}^4
\left(d\omega_i\,\omega_i^{\Delta_i-1}\right)
\delta(P^2)\,\langle12\rangle^4
\left.\det(-\phi^{12}_{12})\right|_{\xi=\lambda_P}.
\label{eq:four-final-match}
\end{equation}
Thus the free-field calculation reproduces the Mellin transform of
the 4-graviton amplitude in \eqref{eq:background-Hodges}.

\paragraph{The \(n\)-point correlator:}
The same construction extends to the $n$-point MHV correlator, with
negative-helicity gravitons at legs $1$ and $2$ and positive-helicity
gravitons at legs $3,\ldots,n$. Following the same Wick contractions
and zero-mode integration as for the 4-point case, one obtains
\begin{equation}
\begin{aligned}
    \mathcal C_n^{\mathrm{BG}}
    &\equiv
    \left\langle
        G^-_{\Delta_1}(1)\,G^-_{\Delta_2}(2)
        \prod_{j=3}^{n}G^+_{\Delta_j}(j)
    \right\rangle
    \\
    &=
    C_-^2
    \int_0^\infty
    \prod_{i=1}^{n}\bigl(d\omega_i\,\omega_i^{\Delta_i-1}\bigr)
    \,\widetilde\Phi_B(P)\,\langle12\rangle^4
    \left.\det\!\bigl(-\phi_{12}^{12}\bigr)\right|_{\xi=\lambda_P},
    \qquad
    P=\sum_{i=1}^{n}\varepsilon_i\omega_i q_i .
\end{aligned}
\label{eq:bg-n-point-correlator}
\end{equation}
Here $\phi_{12}^{12}$ is the $(n-2)\times(n-2)$ minor obtained by
deleting rows and columns $1$ and $2$ from the graviton matrix $\phi$. Since $\det(\phi_{12}^{12})
=(-1)^{n-2}\det(-\phi_{12}^{12})$, the Mellin transform of the
determinant formula proposed in
section~\ref{determinant_continuation} is $ \widetilde M_{n}^{\mathrm{BG}}
    =
    \frac{c}{C_-^2}
    \left(-\frac{\kappa}{2}\right)^{n-2}
    \mathcal C_n^{\mathrm{BG}},~
    c=-\frac{\alpha\kappa^2}{8}.$

To summarize, we have shown that MHV amplitudes of gravitons in the dilaton background in the theory \eqref{lagrangian} can also be obtained from the correlation function of appropriate celestial vertex operators.

%
\section{Discussion}\label{discussion}
%
One of the main results of this paper is a simple prescription for graviton vertex operators in a putative celestial CFT dual consisting of systems of free fields, of the Berkovits-Witten conformal gravity. Going beyond refs.~\cite{Ghorai:2025cg,Ghorai:2026qaj}, we have been able to recover the bulk tree-level MHV amplitudes of this theory as correlation functions of their holographic dual operators we have proposed. Encouraged by this success, we also proposed a prescription (even though similar to, but differing in some essential details from, the BW conformal gravity case) to compute, from the celestial CFT perspective, the tree-level MHV amplitudes in two more theories: (i) pure Einstein gravity and (ii)  MHV tree-level amplitudes of gravitons in a dilaton background.
 
The computations involved are somewhat surprisingly quite simple as we have used only the chiral free-field CFTs on the celestial sphere to construct graviton primary operators. Thus we just had to compute the correlation functions using Wick contractions; with the only subtlety being in handling of the zero-modes of various free fields carefully. 

It will of course be important to understand why one has been able to do this with just free fields. Clearly the fact that these free fields admit the relevant chiral $\mathfrak{bms}_4$ should mean that this symmetry algebra is not only powerful enough to constrain some of the OPEs of relevant celestial vertex operators~\cite{Banerjee:2020zlg,Ghorai:2026qaj,Pate:2019lpp}, but also enough to determine completely the functional dependence of their full correlators. 

We are not proposing that the celestial CFT duals of the gravitational theories considered are simply the free-field theories we used. In particular, there is no reason to believe that the only physically relevant vertex operators of these theories are the graviton and scalar vertex operators we have used in this paper. However, our success should imply that at least the tree-level MHV sectors of the bulk theories are part of the bulk duals of our free-field celestial CFTs. It will be very interesting to find the full bulk duals of our free-field CFTs. The corresponding bulk theories may be some higher-spin theories (just as the free $O(N)$ vector model in three dimensions is known to be dual to the higher-spin Vasiliev theory -- which contains the $AdS_4$ gravity as a subsector~\cite{Klebanov:2002ja,Giombi:2009wh}).  For instance, in the context of the BW conformal gravity, our free-field chiral CFT model for the celestial dual clearly admits higher helicity operators such as $\sim {\cal W}_{CG}^n[X^{2-\Delta}]$ for arbitrary $n$. Is it possible that a higher-spin generalization of the BW conformal gravity such as \cite{Adamo:2016ple} is the actual bulk dual of our free-field theory? We leave such an investigation to future work.

The Einstein theory coupled chirally to a dilaton we have considered is interesting in its own right. We have provided a derivation of its tree-level MHV graviton amplitudes with one external physical scalar particle.  We have used the standard spinor helicity techniques such as the little group rescaling argument, and from the Lagrangian we have fixed all of its possible three-point amplitudes in section~\ref{sec:three-point-amplitudes}. Then we exploited the BCFW technique to construct the higher-point amplitudes with one external scalar particle. One interesting question in this context is to explore what, if any, double copy would produce these amplitudes.

The results presented in this work open up several natural and important avenues for future investigation. One important direction is whether we can also use this type of approach, with possible and necessary modifications, to compute the celestial correlators at one loop, in the MHV case. Along the same line, we can ask whether a possible generalization of the construction presented in this paper could successfully compute the tree-level NMHV amplitudes too.

\section*{Acknowledgements} 
We thank Alok Laddha for helpful discussions. We have benefited from conversations with generative AI models (in particular ChatGPT and Claude) through the course of this work. We acknowledge using Claude in coming up with the answers for the general $n$-point amplitude \eqref{eq:background-general-ansatz} -- we of course take responsibility for the accuracy of these.

\appendix

\section{Zero-mode calculation of \texorpdfstring{\(\eta\)}{eta} and details of Wick contraction}
\label{spector_zero_modes}

\subsection{Zero-modes of the spectator field}
\label{app:eta-zero-modes}

Each negative-helicity graviton operator contains one insertion of
$\Theta_\eta=:\!\eta\partial\eta\!:$. The MHV correlator therefore
contains two such insertions, at $z_1$ and $z_2$. Since $\eta$ has
no self-contraction, its contribution comes entirely from the
integral over its zero modes.
To see why there are four zero modes, recall that $\eta$ has
holomorphic weight $-\tfrac32$. In the coordinate $w=1/z$ near
infinity, it transforms, up to a constant phase, as
$w^3\eta(1/w)$. Regularity at $w=0$ then allows a polynomial
of degree at most three in $z$. Expanding about $z_1$, we write
\begin{equation*}
    \eta_{\mathrm{zm}}(z)
    = \eta_0+\eta_1(z-z_1)+\eta_2(z-z_1)^2+\eta_3(z-z_1)^3 ,
\end{equation*}
where $\eta_0,\ldots,\eta_3$ are independent Grassmann variables.
We choose the zero-mode measure such that
\[
    d^4\eta \equiv d\eta_3\,d\eta_2\,d\eta_1\,d\eta_0,
    \qquad
    \int d^4\eta\,\eta_0\eta_1\eta_2\eta_3=1 .
\]
At $z_1$, we have $\eta_{\mathrm{zm}}(z_1)=\eta_0$ and
$\partial\eta_{\mathrm{zm}}(z_1)=\eta_1$. The first insertion
therefore gives $\eta_0\eta_1$. Since $\eta_0^2=\eta_1^2=0$,
we can drop all terms containing $\eta_0$ or $\eta_1$ in the
second insertion. Writing $z_{21}=z_2-z_1$, we find
\[
\begin{aligned}
    &(\eta_{\mathrm{zm}}\partial\eta_{\mathrm{zm}})(z_1)
     (\eta_{\mathrm{zm}}\partial\eta_{\mathrm{zm}})(z_2)
    \\
    &\qquad
    = \eta_0\eta_1
      \bigl(\eta_2 z_{21}^2+\eta_3 z_{21}^3\bigr)
      \bigl(2\eta_2 z_{21}+3\eta_3 z_{21}^2\bigr)
    \\
    &\qquad
    = \eta_0\eta_1
      \bigl(3\eta_2\eta_3+2\eta_3\eta_2\bigr)z_{21}^4
    \\
    &\qquad
    = \eta_0\eta_1\eta_2\eta_3\,z_{21}^4 ,
\end{aligned}
\]
where the last equality follows from
$\eta_3\eta_2=-\eta_2\eta_3$. Integrating over the four zero
modes and using $z_{21}^4=z_{12}^4$, we obtain
\begin{equation}
    \bigl\langle\Theta_\eta(z_1)\Theta_\eta(z_2)\bigr\rangle_\eta
    =
    \int d^4\eta\,\eta_0\eta_1\eta_2\eta_3\,z_{21}^4
    = z_{12}^4 .
    \label{eq:eta-spectator-zero-modes}
\end{equation}

\subsection{The projected \texorpdfstring{$\beta\gamma$}{beta-gamma} propagator}
\label{app:beta-gamma-wick}

We derive the propagator used in
eq.~\eqref{eq:four-projected-propagator}. Since the two
$\beta\gamma$ pairs are independent, we first consider one pair and
suppress its dotted index. The field $\gamma$ has weight $-\tfrac12$,
so its zero-mode part on the sphere is a linear function of $z$ ($\gamma_{\mathrm{zm}}=\gamma_0+z\,\gamma_1$).
Its values at two distinct points $y_1$ and $y_2$ therefore fix both
zero modes. We use these points to write
$\gamma=\gamma_{\mathrm{zm}}+\gamma'$, with
$\gamma'(y_1)=\gamma'(y_2)=0$. Here we compute the contraction of
the fluctuating field $\gamma'$. The integral over
$\gamma_{\mathrm{zm}}$ is performed separately in the correlator.

For one $\beta\gamma$ pair, we can impose the two conditions by
inserting $\delta(\gamma(y_1))$ and $\delta(\gamma(y_2))$. The
projected propagator is the normalised correlator
\begin{equation}
    \bigl\langle\beta(z_i)\gamma(z_j)\bigr\rangle_{y_1,y_2}
    =
    \frac{
        \bigl\langle
            \beta(z_i)\gamma(z_j)
            \delta(\gamma(y_1))\delta(\gamma(y_2))
        \bigr\rangle
    }{
        \bigl\langle
            \delta(\gamma(y_1))\delta(\gamma(y_2))
        \bigr\rangle
    } .
    \label{eq:app-normalised-beta-gamma}
\end{equation}
The denominator removes the factor contributed by the two delta
insertions themselves.

To evaluate this ratio, we use the bosonisation of the $\beta\gamma$
system described in~\cite{Polchinski:1998rr}.
It expresses
$\beta$ and $\gamma$ in terms of a chiral boson $\varphi$ and an
auxiliary fermionic pair $(\eta_{\mathrm{gh}},\xi_{\mathrm{gh}})$.
The subscript $\mathrm{gh}$ distinguishes this pair from the
spectator field $\eta$ in the graviton operators. In our conventions,
\[
    \beta = :\!e^{-\varphi}\partial\xi_{\mathrm{gh}}\!:,
    \qquad
    \gamma = :\!e^{\varphi}\eta_{\mathrm{gh}}\!:,
    \qquad
    \delta(\gamma)=:\!e^{-\varphi}\!: ,
\]
with
\[
    \varphi(z)\varphi(w)\sim-\log(z-w),
    \qquad
    \xi_{\mathrm{gh}}(z)\eta_{\mathrm{gh}}(w)
    \sim\frac{1}{z-w}.
\]

The boson and the fermionic pair are independent, so the numerator
of eq.~\eqref{eq:app-normalised-beta-gamma} factorises as
\begin{align*}
    &\bigl\langle
        \beta(z_i)\gamma(z_j)
        \delta(\gamma(y_1))\delta(\gamma(y_2))
    \bigr\rangle =
    \bigl\langle
        e^{-\varphi(z_i)}e^{\varphi(z_j)}
        e^{-\varphi(y_1)}e^{-\varphi(y_2)}
    \bigr\rangle_{\varphi}
    \bigl\langle
        \partial\xi_{\mathrm{gh}}(z_i)\eta_{\mathrm{gh}}(z_j)
    \bigr\rangle .
\end{align*}
In the bosonic factor, two exponentials with charges $a$ and $b$
contribute $(z-w)^{-ab}$. The four charges are $-1,+1,-1,-1$,
whose sum is $-2$, as required on the sphere. Multiplying the
pairwise contractions gives
\[
    \bigl\langle
        e^{-\varphi(z_i)}e^{\varphi(z_j)}
        e^{-\varphi(y_1)}e^{-\varphi(y_2)}
    \bigr\rangle_{\varphi}
    =
    \frac{z_{ij}(z_j-y_1)(z_j-y_2)}
         {(z_i-y_1)(z_i-y_2)(y_1-y_2)} .
\]
The fermionic factor follows by differentiating the
$\xi_{\mathrm{gh}}\eta_{\mathrm{gh}}$ propagator,
\[
    \bigl\langle
        \partial\xi_{\mathrm{gh}}(z_i)\eta_{\mathrm{gh}}(z_j)
    \bigr\rangle
    = \partial_{z_i}\frac{1}{z_{ij}}
    = -\frac{1}{z_{ij}^2}.
\]
The factor of $z_{ij}$ from the bosonic contraction cancels one
power of $z_{ij}$ in this double pole. The numerator is therefore
\[
    \bigl\langle
        \beta(z_i)\gamma(z_j)
        \delta(\gamma(y_1))\delta(\gamma(y_2))
    \bigr\rangle
    =
    -\frac{(z_j-y_1)(z_j-y_2)}
          {z_{ij}(z_i-y_1)(z_i-y_2)(y_1-y_2)} .
\]
The same exponential contraction gives the denominator,
\[
    \bigl\langle\delta(\gamma(y_1))\delta(\gamma(y_2))\bigr\rangle
    =
    \bigl\langle e^{-\varphi(y_1)}e^{-\varphi(y_2)}\bigr\rangle
    = \frac{1}{y_1-y_2}.
\]
Taking the ratio and restoring the dotted indices, we obtain
\begin{equation}
    \bigl\langle
        \beta_{\dot\alpha}(z_i)\gamma^{\dot\beta}(z_j)
    \bigr\rangle_{y_1,y_2}
    = -\delta_{\dot\alpha}^{\dot\beta}R_{ij},
    \qquad
    R_{ij}
    = \frac{1}{z_{ij}}
      \frac{(z_j-y_1)(z_j-y_2)}
           {(z_i-y_1)(z_i-y_2)} .
    \label{eq:app-projected-beta-gamma}
\end{equation}
The numerator vanishes when $z_j=y_1$ or $z_j=y_2$, as required
by the conditions on $\gamma'$. As $z_i\to z_j$ away from these
points, the ratio of reference-point factors tends to one, giving
the OPE $-\delta_{\dot\alpha}^{\dot\beta}/z_{ij}$.

\section{Soft theorems and symmetry algebra}
\label{app:soft-algebra}

In this appendix, we derive the leading and subleading soft graviton
theorems directly from the free-field representations of the graviton
primaries in sections~\ref{conformal_mvh_amp} and~\ref{mhv_einstein gravity}.
We then compute the OPEs of the soft currents to determine the symmetry
algebra in each theory.

When the energy \(\omega\) of an outgoing positive-helicity graviton
tends to zero, the leading and subleading terms in the tree-level
amplitude are of order \(\omega^{-1}\) and \(\omega^0\),
respectively~\cite{Weinberg:1965nx,Cachazo:2014fwa}.
The Mellin transform in \(\omega\) turns these terms into simple poles
at \(\Delta=1\) and \(\Delta=0\). We therefore define \cite{Banerjee:2020zlg,Donnay:2018neh,Guevara:2021abz,Strominger:2021mtt}
\begin{equation}
  H^1(z,\bar z)
  =\lim_{\Delta\to1}(\Delta-1)G^+_\Delta(z,\bar z),
  \qquad
  H^0(z,\bar z)
  =\lim_{\Delta\to0}\Delta\,G^+_\Delta(z,\bar z).
\end{equation}
Following the notation of section~\ref{sec:cg-free-fields}, we write
\begin{equation}
\label{eq:app-soft-current-expansion}
\begin{aligned}
  H^1(z,\bar z)
    &=H^1_{1/2}(z)+\bar z\,H^1_{-1/2}(z),\\
  H^0(z,\bar z)
    &=H^0_1(z)+\bar z\,H^0_0(z)+\bar z^2 H^0_{-1}(z).
\end{aligned}
\end{equation}
The two coefficients of \(H^1\) are the holomorphic supertranslation
currents. The three coefficients of \(H^0\) generate the
\(\mathfrak{sl}(2,\mathbb R)_k\) current algebra~\cite{Banerjee:2020zlg}.
Their OPEs with a hard primary give the contribution of that insertion
to the corresponding soft Ward identity.

In the graviton OPEs below, we write \(\Delta=\Delta_i+\Delta_j\)
and denote the Euler beta function by \(B(a,b)\). In the OPEs of two
hard graviton primaries, we take both gravitons to be outgoing,
\(\varepsilon_i=\varepsilon_j=+1\). For the soft theorems, we take
the soft graviton at leg~\(i\) to be outgoing, \(\varepsilon_i=+1\),
while the hard particle at leg~\(j\) can be either outgoing
\((\varepsilon_j=+1)\) or incoming \((\varepsilon_j=-1)\).

\subsection{Conformal gravity}
\label{app:soft-conformal-gravity}

Using the free-field representation~\eqref{eq:cg-positive-scalar}, we
first compute the OPE of two positive-helicity gravitons. Keeping the
primary contributions, we find
\begin{equation}
\begin{aligned}
  G^+_{\Delta_i}(i)\,G^+_{\Delta_j}(j)
  \sim{}&
  -\frac{\bar z_{ij}}{z_{ij}}\,
   B(\Delta_i-1,\Delta_j-1)\,G^+_{\Delta}(j)\\
  &-\frac{\bar z_{ij}^{\,2}}{z_{ij}^{\,2}}\,
   B(\Delta_i,\Delta_j)\,\Phi_{\Delta}(j)+\cdots .
\end{aligned}
\end{equation}
A single contraction of \(\widetilde\beta_i\) with \(X_j\), or of
\(\widetilde\beta_j\) with \(X_i\), gives a simple pole. Contracting
both pairs gives a double pole whose coefficient contains the scalar
primary \(\Phi_\Delta\). These terms agree with the collinear limit
of the Berkovits--Witten MHV amplitudes~\cite{Ghorai:2025cg,Ghorai:2026qaj}.

Since \(G^-_{\Delta_j}\) contains no \(\beta_{\dot\alpha}\), only a
single contraction is possible in the mixed-helicity OPE. Through
order \(\bar z_{ij}^{\,2}\), we obtain
\begin{equation}
\begin{aligned}
  G^+_{\Delta_i}(i)\,G^-_{\Delta_j}(j)
  \sim{}&
  -\frac{\bar z_{ij}}{z_{ij}}\,
   B(\Delta_i-1,\Delta_j+3)\,G^-_{\Delta}(j)\\
  &-\frac{\bar z_{ij}^{\,2}}{z_{ij}}\,
   B(\Delta_i,\Delta_j+3)\,\partial_{\bar z_j}G^-_{\Delta}(j)
   +\cdots .
\end{aligned}
\end{equation}

\paragraph{Leading and subleading soft gravitons.}
The poles of \(G^+_{\Delta_i}(i)\) come from the factor
\(\Gamma(\Delta_i-2)\) in~\eqref{eq:cg-positive-scalar}. For
\(s=1,0,-1,\ldots\), the residues are
\begin{equation}
\label{eq:app-soft-residues}
  H^s(i)
  =\lim_{\Delta_i\to s}(\Delta_i-s)G^+_{\Delta_i}(i)
  =\frac{(-1)^{2-s}}{(2-s)!}\,
    \mathcal W_{\mathrm{CG}}\!\left[X_i^{2-s}\right].
\end{equation}
In particular,
\begin{equation*}
  H^1(i)=-\widetilde\beta_i,
  \qquad
  H^0(i)={:}\widetilde\beta_i X_i{:}.
\end{equation*}
Using \(\widetilde\beta=\bar z\,\beta_{\dot{1}}-\beta_{\dot{2}}\) and
\(X=\gamma^{\dot{1}}+\bar z\,\gamma^{\dot{2}}\), we read off the currents
in~\eqref{eq:app-soft-current-expansion},
\begin{equation}
\begin{aligned}
  H^1_{1/2}&=\beta_{\dot{2}}, & H^1_{-1/2}&=-\beta_{\dot{1}},\\
  H^0_1&=-{:}\beta_{\dot{2}}\gamma^{\dot{1}}{:}, &
  H^0_{-1}&={:}\beta_{\dot{1}}\gamma^{\dot{2}}{:},\\
  H^0_0&={:}\beta_{\dot{1}}\gamma^{\dot{1}}{:}-{:}\beta_{\dot{2}}\gamma^{\dot{2}}{:}.
\end{aligned}
\end{equation}
The OPEs of \(H^1\) with the graviton and scalar primaries are
\begin{equation}
\label{eq:app-leading-soft}
\begin{aligned}
  H^1(i)\,G^\pm_{\Delta_j}(j)
    &\sim -\varepsilon_j\,\frac{\bar z_{ij}}{z_{ij}}\,G^\pm_{\Delta_j+1}(j),\\
  H^1(i)\,\Phi_{\Delta_j}(j)
    &\sim -\varepsilon_j\,\frac{\bar z_{ij}}{z_{ij}}\,\Phi_{\Delta_j+1}(j).
\end{aligned}
\end{equation}
Thus the leading soft graviton raises the scaling dimension of each
hard primary by one and preserves its helicity. At subleading order,
we find
\begin{equation}
\label{eq:app-cg-subleading-soft}
\begin{aligned}
  H^0(i)\,G^+_{\Delta_j}(j)
  &\sim \frac{\bar z_{ij}}{z_{ij}}
        \bigl(\Delta_j-2-\bar z_{ij}\partial_{\bar z_j}\bigr)
        G^+_{\Delta_j}(j)
        -\frac{\bar z_{ij}^{\,2}}{z_{ij}^{\,2}}\,\Phi_{\Delta_j}(j),\\
  H^0(i)\,G^-_{\Delta_j}(j)
  &\sim \frac{\bar z_{ij}}{z_{ij}}
        \bigl(\Delta_j+2-\bar z_{ij}\partial_{\bar z_j}\bigr)
        G^-_{\Delta_j}(j),\\
  H^0(i)\,\Phi_{\Delta_j}(j)
  &\sim \frac{\bar z_{ij}}{z_{ij}}
        \bigl(\Delta_j-\bar z_{ij}\partial_{\bar z_j}\bigr)
        \Phi_{\Delta_j}(j).
\end{aligned}
\end{equation}
The scalar term in the \(G^+G^+\) OPE is proportional to
\(B(\Delta_i,\Delta_j)\). This function is regular at \(\Delta_i=1\)
and has residue one at \(\Delta_i=0\). The leading soft theorem
therefore retains Weinberg's form. At subleading order, the double
pole in the first line of~\eqref{eq:app-cg-subleading-soft} converts
a hard positive-helicity graviton into a scalar of the same scaling
dimension, in agreement with ref.~\cite{Ghorai:2025cg}.

\paragraph{Current algebra.}
We can obtain all the current OPEs by contracting the free fields in
\(H^0\) and \(H^1\) before expanding in \(\bar z_i\) and \(\bar z_j\).
This gives
\begin{equation}
\label{eq:app-affine-sl2}
\begin{aligned}
  H^0(i)\,H^0(j)
  &\sim \frac{\bar z_{ij}^{\,2}}{z_{ij}^{\,2}}
       -\frac{\bar z_{ij}}{z_{ij}}
        \bigl(2+\bar z_{ij}\partial_{\bar z_j}\bigr)H^0(j),\\
  H^0(i)\,H^1(j)
  &\sim -\frac{\bar z_{ij}}{z_{ij}}
        \bigl(1+\bar z_{ij}\partial_{\bar z_j}\bigr)H^1(j),\\
  H^1(i)\,H^1(j)&\sim 0.
\end{aligned}
\end{equation}
For example, the coefficient of \(\bar z_i\bar z_j\) in the first
line gives the OPE of \(H^0_0\) with itself. The nonzero singular
OPEs among the three \(\mathfrak{sl}(2,\mathbb R)_k\) currents, up to
interchange of the insertions, are
\begin{equation}
\label{eq:app-soft-levels}
\begin{aligned}
  H^0_0(z_i)\,H^0_0(z_j)&\sim-\frac{2}{z_{ij}^2},\\
  H^0_0(z_i)\,H^0_{\pm1}(z_j)&\sim
      \mp\frac{2H^0_{\pm1}(z_j)}{z_{ij}},\\
  H^0_1(z_i)\,H^0_{-1}(z_j)&\sim
      \frac{1}{z_{ij}^2}+\frac{H^0_0(z_j)}{z_{ij}}.
\end{aligned}
\end{equation}
%
In the normalisation of section~\ref{sec:cg-free-fields}, we denote
the coefficient of \(1/z_{ij}^2\) in the \(H^0_0H^0_0\) OPE by
\(2k\), so that \(k=-1\).
The nonzero OPEs of the \(H^0_a\) currents with the supertranslation
currents follow from the second line of~\eqref{eq:app-affine-sl2},
\begin{equation*}
\begin{aligned}
 H^0_0(z_i)\,H^1_{1/2}(z_j)&\sim-\frac{H^1_{1/2}(z_j)}{z_{ij}},
 & H^0_0(z_i)\,H^1_{-1/2}(z_j)&\sim \frac{H^1_{-1/2}(z_j)}{z_{ij}},\\
 H^0_1(z_i)\,H^1_{-1/2}(z_j)&\sim \frac{H^1_{1/2}(z_j)}{z_{ij}},
 & H^0_{-1}(z_i)\,H^1_{1/2}(z_j)&\sim-\frac{H^1_{-1/2}(z_j)}{z_{ij}}.
\end{aligned}
\end{equation*}
Thus \(H^1_{1/2}\) and \(H^1_{-1/2}\) form a doublet under the global
\(\mathfrak{sl}(2,\mathbb R)\) algebra. The currents \(H^0_a\), with \(a=1,0,-1\), have holomorphic
weight \(1\), while \(H^1_r\), with \(r=\pm \frac{1}{2}\), have weight \(3/2\).
Together with \(T(z)\), they generate the chiral
\(\mathfrak{bms}_4\) algebra.

\subsection{Einstein gravity}
\label{app:soft-einstein-gravity}

Unlike in conformal gravity, the \(G^+G^+\) OPE in pure Einstein
gravity has only a simple holomorphic pole. The double contraction
of the \(bc\) fields cancels the double pole from the \(\beta\gamma\)
contractions. For two positive-helicity graviton primaries
\(G^+\) in~\eqref{eq:einstein-mhv-vertices}, the singular terms
through order \(\bar z_{ij}^{\,2}\) are~\cite{Pate:2019lpp,Adamo:2021zpw}
\begin{equation}
\begin{aligned}
  G^+_{\Delta_i}(i)\,G^+_{\Delta_j}(j)
  \sim{}&
  -\frac{\bar z_{ij}}{z_{ij}}\,
   B(\Delta_i-1,\Delta_j-1)\,G^+_{\Delta}(j)\\
  &-\frac{\bar z_{ij}^{\,2}}{z_{ij}}\,
   B(\Delta_i,\Delta_j-1)\,\partial_{\bar z_j}G^+_{\Delta}(j)
   +\cdots .
\end{aligned}
\end{equation}
If \(j\) is the fixed leg, we replace \(G^+\) at \(j\) by
\(G^{+,\mathrm{fixed}}\) on both sides. The mixed-helicity OPE
is the same as in conformal gravity,
\begin{equation}
\begin{aligned}
  G^+_{\Delta_i}(i)\,G^-_{\Delta_j}(j)
  \sim{}&
  -\frac{\bar z_{ij}}{z_{ij}}\,
   B(\Delta_i-1,\Delta_j+3)\,G^-_{\Delta}(j)\\
  &-\frac{\bar z_{ij}^{\,2}}{z_{ij}}\,
   B(\Delta_i,\Delta_j+3)\,\partial_{\bar z_j}G^-_{\Delta}(j)
   +\cdots .
\end{aligned}
\end{equation}
Indeed, the \(bc\) fields in \(G^+_{\Delta_i}\) have no contraction
with \(G^-_{\Delta_j}\), and the dressing \(A(z_j)\) has a regular
OPE with \(G^+_{\Delta_i}\).

\paragraph{Leading and subleading soft gravitons.}
We choose a hard positive-helicity graviton to be the fixed leg and
take the soft limit of \(G^+_{\Delta_i}(i)\). For \(s=1,0,-1,\ldots\),
we find
\begin{equation}
\label{eq:app-einstein-soft-residues}
  H^s_{\mathrm E}(i)
  =\lim_{\Delta_i\to s}(\Delta_i-s)G^+_{\Delta_i}(i)
  =\frac{(-1)^{2-s}}{(2-s)!}\,
    \mathcal W_{\mathrm E}\!\left[X_i^{2-s}\right].
\end{equation}
The \(bc\) term in \(\mathcal W_{\mathrm E}[f]\) contains two
derivatives of \(f\) with respect to \(\gamma^{\dot\alpha}\).
It vanishes for \(f=X_i\) and gives \({:}\widetilde b_i c_i{:}\)
for \(f=X_i^2/2\).
We recover the two soft operators of section~\ref{mhv_einstein gravity},
\begin{equation*}
  H^1_{\mathrm E}(i)=-\widetilde\beta_i,
  \qquad
  H^0_{\mathrm E}(i)={:}\widetilde\beta_i X_i{:}
                       +{:}\widetilde b_i c_i{:}.
\end{equation*}
Their OPEs with the hard graviton primaries are
\begin{equation}
\label{eq:app-subleading-soft}
\begin{aligned}
  H^1_{\mathrm E}(i)\,G^\pm_{\Delta_j}(j)
  &\sim -\varepsilon_j\,\frac{\bar z_{ij}}{z_{ij}}\,G^\pm_{\Delta_j+1}(j),\\
  H^0_{\mathrm E}(i)\,G^+_{\Delta_j}(j)
  &\sim \frac{\bar z_{ij}}{z_{ij}}
        \bigl(\Delta_j-2-\bar z_{ij}\partial_{\bar z_j}\bigr)
        G^+_{\Delta_j}(j),\\
  H^0_{\mathrm E}(i)\,G^-_{\Delta_j}(j)
  &\sim \frac{\bar z_{ij}}{z_{ij}}
        \bigl(\Delta_j+2-\bar z_{ij}\partial_{\bar z_j}\bigr)
        G^-_{\Delta_j}(j).
\end{aligned}
\end{equation}
The same relations hold for \(G^{+,\mathrm{fixed}}_{\Delta_j}\)
at the hard leg. Comparing with~\eqref{eq:app-cg-subleading-soft},
we see that the scalar contribution is absent in Einstein gravity.

\paragraph{Current algebra.}
We expand \(H^1_{\mathrm E}\) and \(H^0_{\mathrm E}\) as
in~\eqref{eq:app-soft-current-expansion}, denoting their coefficients
by \(H^1_{r,\mathrm E}\) and \(H^0_{a,\mathrm E}\), respectively.
The double contractions of \({:}\widetilde b_i c_i{:}\) with
\({:}\widetilde b_j c_j{:}\) give
\(-\bar z_{ij}^{\,2}/z_{ij}^{\,2}\). This cancels the first term
in the \(H^0H^0\) OPE in~\eqref{eq:app-affine-sl2}, leaving
\begin{equation*}
\begin{aligned}
  H^0_{\mathrm E}(i)\,H^0_{\mathrm E}(j)
  &\sim-\frac{\bar z_{ij}}{z_{ij}}
       \bigl(2+\bar z_{ij}\partial_{\bar z_j}\bigr)H^0_{\mathrm E}(j),\\
  H^0_{\mathrm E}(i)\,H^1_{\mathrm E}(j)
  &\sim-\frac{\bar z_{ij}}{z_{ij}}
       \bigl(1+\bar z_{ij}\partial_{\bar z_j}\bigr)H^1_{\mathrm E}(j),\\
  H^1_{\mathrm E}(i)\,H^1_{\mathrm E}(j)&\sim0.
\end{aligned}
\end{equation*}
The simple poles are the same in both theories. In Einstein gravity,
the \(H^0_{0,\mathrm E}H^0_{0,\mathrm E}\) OPE is regular. Thus the
currents, together with \(T(z)\), generate the chiral
\(\mathfrak{bms}_4\) algebra at \(k=0\).

\paragraph{Higher soft currents.}
The next residue in~\eqref{eq:app-einstein-soft-residues} gives the
subsubleading soft graviton \(H^{-1}_{\mathrm E}(i)
=-\mathcal W_{\mathrm E}[X_i^3]/6\). Writing
\(2\bar h_j=\Delta_j\mp2\) for \(G^\pm_{\Delta_j}\), we obtain
\begin{equation}
\label{eq:app-einstein-subsubleading}
\begin{aligned}
 H^{-1}_{\mathrm E}(i)\,G^\pm_{\Delta_j}(j)
 &\sim -\varepsilon_j\,\frac{\bar z_{ij}}{2z_{ij}}
 \Bigl[2\bar h_j(2\bar h_j-1)
       -4\bar h_j\,\bar z_{ij}\partial_{\bar z_j}
       +\bar z_{ij}^{\,2}\partial_{\bar z_j}^2\Bigr]
       G^\pm_{\Delta_j-1}(j).
\end{aligned}
\end{equation}
For \(G^{+,\mathrm{fixed}}_{\Delta_j}\), the same expression holds
with \(2\bar h_j=\Delta_j-2\).

To determine the algebra of the entire tower, consider two polynomials
\(f\) and \(g\) in \(\gamma^{\dot1}\) and \(\gamma^{\dot2}\).
The double contractions cancel between the \(\beta\gamma\) and
\(bc\) systems. The single contractions give
\begin{equation}
\label{eq:app-hamiltonian-ope}
  \mathcal W_{\mathrm E}[f](z_i)\,\mathcal W_{\mathrm E}[g](z_j)
  \sim \frac{1}{z_{ij}}\,
  \mathcal W_{\mathrm E}\!\left[
    \epsilon^{\dot\alpha\dot\beta}
    (\partial_{\dot\alpha}f)(\partial_{\dot\beta}g)
  \right](z_j).
\end{equation}
Here \(\epsilon^{\dot1\dot2}=1\) and
\(\partial_{\dot\alpha}=\partial/\partial\gamma^{\dot\alpha}\).
Following refs.~\cite{Guevara:2021abz,Strominger:2021mtt}, we write
the coefficients of \(H^{4-2p}_{\mathrm E}\) in the
\(w_{1+\infty}\) basis,
\begin{equation}
\label{eq:app-w-currents}
  w^p_m(z)=\frac{(-1)^{2p-2}}{2}\,
  \mathcal W_{\mathrm E}\!\left[
    (\gamma^{\dot1})^{p-1+m}(\gamma^{\dot2})^{p-1-m}
  \right](z),
  \qquad m=1-p,\ldots,p-1 .
\end{equation}
Here \(p=1,\tfrac32,2,\tfrac52,\ldots\), and \(m\) increases in
steps of one. Since \(\mathcal W_{\mathrm E}[1]=0\), we have
\(w^1_0=0\). For \(p\geq\tfrac32\), expanding \(X^{2p-2}\) gives
\begin{equation*}
  H_{\mathrm E}^{4-2p}(z,\bar z)
  =2\sum_{m=1-p}^{p-1}
    \frac{\bar z^{\,p-1-m}}{(p-1+m)!\,(p-1-m)!}\,w^p_m(z).
\end{equation*}
In particular, the leading and subleading currents are
\begin{equation*}
\begin{gathered}
  H^1_{1/2,\mathrm E}=2w^{3/2}_{1/2},
  \qquad H^1_{-1/2,\mathrm E}=2w^{3/2}_{-1/2},\\
  H^0_{1,\mathrm E}=w^2_1,\qquad
  H^0_{0,\mathrm E}=2w^2_0,\qquad
  H^0_{-1,\mathrm E}=w^2_{-1}.
\end{gathered}
\end{equation*}
Substituting the monomials in~\eqref{eq:app-w-currents}
into~\eqref{eq:app-hamiltonian-ope}, we obtain
\begin{equation}
\label{eq:app-wedge-ope}
  w^p_m(z_i)\,w^q_n(z_j)
  \sim \frac{m(q-1)-n(p-1)}{z_{ij}}\,
       w^{p+q-2}_{m+n}(z_j).
\end{equation}
For the modes \(w^p_{m,\ell}=\oint\frac{dz}{2\pi i}\,z^\ell w^p_m(z)\),
this gives
\begin{equation}
\label{eq:app-wedge-modes}
  [w^p_{m,\ell},w^q_{n,t}]
  =\bigl[m(q-1)-n(p-1)\bigr]\,w^{p+q-2}_{m+n,\ell+t}.
\end{equation}
This is the loop algebra of the wedge subalgebra of
\(w_{1+\infty}\) that follows from the tree-level soft graviton
theorems~\cite{Strominger:2021mtt}.

\section {Three-point amplitudes from the chiral cubic interaction term}
\label{app:weyl-duality}
In this appendix, we analyse the chiral cubic interaction term and show that the complex scalar $ \Phi $ couples to two negative-helicity gravitons, whereas its complex conjugate $ \Phi^* $ couples to two positive-helicity gravitons. There are no mixed-helicity three-point amplitudes coming from this term.
We first derive the following relations used in section~\ref{One_scalar_two_gravitons}:
\begin{equation}
\widetilde C^{(1)}(h^-) = -iC^{(1)}(h^-),
\qquad
\widetilde C^{(1)}(h^+) = +iC^{(1)}(h^+).
\label{eq:weyl-helicity-duality}
\end{equation}
The signs depend on the orientation and outgoing polarization convention.

\subsection*{Conventions and the Hodge dual}

Our conventions are
\begin{equation}
\eta_{\mu\nu}
=
\operatorname{diag}(1,-1,-1,-1),
\qquad
\varepsilon_{0123}=-1,
\qquad
\varepsilon^{0123}=+1.
\end{equation}
We raise and lower indices with $\eta_{\mu\nu}$ and define
\begin{equation}
\widetilde f_{\mu\nu}
\equiv
\frac12\varepsilon_{\mu\nu}{}^{\rho\sigma}
f_{\rho\sigma}.
\label{eq:hodge-definition}
\end{equation}
The Hodge dual obeys
\begin{equation}
\widetilde{\widetilde f}=-f,
\end{equation}
where we used
\begin{equation}
\varepsilon_{\mu\nu}{}^{\rho\sigma}
\varepsilon_{\rho\sigma}{}^{\alpha\beta}
=
-2\left(
\delta_\mu^\alpha\delta_\nu^\beta
-
\delta_\mu^\beta\delta_\nu^\alpha
\right).
\end{equation}
For the Weyl tensor, the dual acts on the first index pair:
\begin{equation}
\widetilde C_{\mu\nu\rho\sigma}
=
\frac12\varepsilon_{\mu\nu}{}^{\alpha\beta}
C_{\alpha\beta\rho\sigma}.
\end{equation}
The chiral projections are
\begin{equation}
W_\pm
=
\frac12(C\mp i\widetilde C),
\qquad
\widetilde W_\pm=\pm iW_\pm,
\label{eq:chiral-projectors-appendix}
\end{equation}
where we have suppressed the spacetime indices.

\subsection*{Outgoing circular polarizations}
Let us take a null momentum along the positive $z$-axis:
\begin{equation}
k^\mu=(E,0,0,E),
\qquad
k_\mu=(E,0,0,-E),
\qquad E>0,
\end{equation}
and choose the outgoing polarization vectors
\begin{equation}
\epsilon_\pm^{\mu *} = \frac{1}{\sqrt2}(0,1,\mp i,0).
\label{eq:outgoing-polarizations}
\end{equation}
The corresponding helicity-$\pm2$ tensors are
\begin{equation}
\epsilon_{\mu\nu}^{\pm *} = \epsilon_{\pm\mu}^*\epsilon_{\pm\nu}^*.
\end{equation}
The star denotes complex conjugation.
These vectors obey
\begin{equation}
k\cdot \epsilon_\pm^*=0,
\qquad
\epsilon_\pm^*\cdot \epsilon_\pm^*=0,
\qquad
\epsilon_+^*\cdot \epsilon_-^*=-1,
\end{equation}
which implies that the polarization tensors are transverse and traceless:
\begin{equation}
k^\mu \epsilon_{\mu\nu}^{\pm *}=0,
\qquad
\eta^{\mu\nu}\epsilon_{\mu\nu}^{\pm *}=0.
\end{equation}

We define
\begin{equation}
f_{\mu\nu}^{\pm} = k_\mu \epsilon_{\pm\nu}^* - k_\nu \epsilon_{\pm\mu}^*.
\label{eq:f-definition-appendix}
\end{equation}
These are invariant under $\epsilon_{\pm\mu}^*\to \epsilon_{\pm\mu}^*+\beta k_\mu$.

One can also check that 
\begin{equation}
\widetilde f^\pm_{\mu\nu}
=
\pm i f^\pm_{\mu\nu}.
\label{eq:f-duality-appendix}
\end{equation}
The two circular polarizations therefore have opposite duality
eigenvalues, fixed by our orientation and polarization conventions.

\subsection*{From the polarization tensor to the Weyl tensor}

We now expand the metric as
\begin{equation}
g_{\mu\nu} = \eta_{\mu\nu}+\kappa h_{\mu\nu},
\end{equation}
and consider the plane wave
\begin{equation}
h_{\mu\nu}(x) = \epsilon_{\pm\mu}^*\epsilon_{\pm\nu}^*e^{ik\cdot x}.
\end{equation}
Our curvature convention gives
\begin{equation}
R^{(1)}_{\mu\nu\rho\sigma}
=
\frac{\kappa}{2}
\left(
\partial_\rho\partial_\nu h_{\mu\sigma}
+
\partial_\sigma\partial_\mu h_{\nu\rho}
-
\partial_\sigma\partial_\nu h_{\mu\rho}
-
\partial_\rho\partial_\mu h_{\nu\sigma}
\right),
\end{equation}
where the superscript $(1)$ denotes terms linear in $h$, including the factor of $\kappa$.
Substituting the plane wave and omitting its exponential gives
\begin{align}
R^{(1)}_{\mu\nu\rho\sigma}
=
\frac{\kappa}{2}\bigl(
&k_\mu k_\rho \epsilon_{\pm\nu}^*\epsilon_{\pm\sigma}^*
-k_\mu k_\sigma \epsilon_{\pm\nu}^*\epsilon_{\pm\rho}^*
-k_\nu k_\rho \epsilon_{\pm\mu}^*\epsilon_{\pm\sigma}^*
+k_\nu k_\sigma \epsilon_{\pm\mu}^*\epsilon_{\pm\rho}^*
\bigr)\,,
\end{align}
which can be written as
\begin{equation}
R^{(1)}_{\mu\nu\rho\sigma}
=
\frac{\kappa}{2}
f^\pm_{\mu\nu}f^\pm_{\rho\sigma}.
\end{equation}
The on-shell conditions
$k^2=k\cdot \epsilon_\pm^*=(\epsilon_\pm^*)^2=0$ imply
\begin{equation}
R^{(1)}_{\mu\nu}=0,
\qquad
R^{(1)}=0.
\end{equation}
The Weyl tensor therefore reduces to
\begin{equation}
C^{(1)}_{\mu\nu\rho\sigma}(h^\pm)
=
R^{(1)}_{\mu\nu\rho\sigma}(h^\pm)
=
\frac{\kappa}{2}
f^\pm_{\mu\nu}f^\pm_{\rho\sigma}.
\label{eq:weyl-factorization-appendix}
\end{equation}

Dualizing the first pair and using \eqref{eq:f-duality-appendix} gives
\begin{align}
\widetilde C^{(1)}_{\mu\nu\rho\sigma}(h^\pm)
= \pm iC^{(1)}_{\mu\nu\rho\sigma}(h^\pm)\,,
\end{align}
which we have used in section~\ref{One_scalar_two_gravitons}. There is one factor of $\pm i$ because only the first index pair is dualized. 
\subsubsection*{Consequences for the chiral scalar interactions}
The projectors \eqref{eq:chiral-projectors-appendix} give
\begin{align}
W_-^{(1)}(h^-)&=C^{(1)}(h^-),
&
W_+^{(1)}(h^-)&=0,
\\
W_+^{(1)}(h^+)&=C^{(1)}(h^+),
&
W_-^{(1)}(h^+)&=0.
\end{align}
Therefore, in the interaction
\begin{equation}
\mathcal L_{\mathrm{chiral}}
=
-\frac{\alpha}{4}\sqrt{-g}
\left(\Phi W_-^2+\Phi^*W_+^2\right),
\end{equation}
$\Phi$ couples to two negative-helicity gravitons and $\Phi^*$ to
two positive-helicity gravitons. Mixed helicities give zero.

Reversing the orientation while keeping the polarizations fixed changes
the sign of the dual and interchanges the $W_-$ and $W_+$ helicity assignments.

\section{Reduction to the graviton Hodges matrix}
\label{app:hodges}

For $P=p_1+p_2+p_3+p_4=-q$, the five-point result
\eqref{eq:M5-det} is
\begin{equation}
M_5(\Phi_q,1^-,2^-,3^+,4^+)
=\mathcal N\det(\psi_{ij})_{i,j=3,4},
\qquad
\mathcal N=c\left(\frac{\kappa}{2}\right)^2\langle12\rangle^4,
\end{equation}
with $c$ and $\psi_{ij}$ as in
\eqref{eq:five-point-normalization} and \eqref{eq:phi-matrix}.
Schouten's identity gives
\begin{equation}
\psi_{ii}(x,y)-\psi_{ii}(x',y)
=\frac{\langle xx'\rangle}
{\langle xi\rangle\langle x'i\rangle\langle yi\rangle}
\sum_{m\neq i}[im]\langle ym\rangle=0,
\label{eq:Hodges-reference-independence}
\end{equation}
where the sum includes the scalar leg and vanishes by momentum
conservation. The same argument applies to $y$.

Choosing $x=y=\lambda_q$ removes the $m=q$ term:
\begin{equation}
\psi_{ii}
=-\sum_{\substack{m=1\\m\neq i}}^4
\frac{[im]\langle qm\rangle^2}
{\langle im\rangle\langle qi\rangle^2},
\qquad i=3,4.
\end{equation}
Since $q=-P$ is null, for nonzero $P$ their spinors obey
\begin{equation}
\lambda_q=t\lambda_P,
\qquad
\widetilde\lambda_q=-t^{-1}\widetilde\lambda_P,
\qquad t\neq0.
\end{equation}
The rescaling cancels in each ratio
$\langle qm\rangle^2/\langle qi\rangle^2$, so
\begin{equation}
(\psi_{ij})_{i,j=3,4}
=\left.\phi^{12}_{12}\right|_{\xi=\lambda_P}.
\end{equation}
The block has size $2\times2$; hence
$\det\phi^{12}_{12}=\det(-\phi^{12}_{12})$. Therefore,
\begin{equation}
\left.M_5\right|_{P^2=0}
=c\left(\frac{\kappa}{2}\right)^2\langle12\rangle^4
\left.\det(-\phi^{12}_{12})\right|_{\xi=\lambda_P}.
\label{eq:on-shell-Hodges-reduction}
\end{equation}
For the source-free dilaton background, substituting \eqref{eq:on-shell-Hodges-reduction}
into \eqref{eq:source_integrated} gives \eqref{eq:background-Hodges}, with
$\widetilde\Phi_B(P)=\mu(2\pi)^4\delta(P^2)$ and
$c(\kappa/2)^2=-\alpha\kappa^4/32$.

\end{document}